\documentclass[letterpaper]{article} % DO NOT CHANGE THIS
\usepackage{aaai2027}  % DO NOT CHANGE THIS
\usepackage[hyphens]{url}  % DO NOT CHANGE THIS
\usepackage{graphicx} % DO NOT CHANGE THIS
\usepackage{natbib}  % DO NOT CHANGE THIS AND DO NOT ADD ANY OPTIONS TO IT
\usepackage{caption} % DO NOT CHANGE THIS AND DO NOT ADD ANY OPTIONS TO IT
\usepackage{algorithm}
\usepackage{algorithmic}

\usepackage{newfloat}
\usepackage{listings}
\DeclareCaptionStyle{ruled}{labelfont=normalfont,labelsep=colon,strut=off} % DO NOT CHANGE THIS
\floatstyle{ruled}
\newfloat{listing}{tb}{lst}{}
\floatname{listing}{Listing}

\usepackage{booktabs}

\usepackage{amsmath}
\usepackage[most]{tcolorbox}  % prompt-template boxes
\usepackage{enumitem}
\usepackage{multirow}
\usepackage{colortbl}  % \cellcolor in tables; aaai2027.sty loads xcolor itself (don't load it again)
\graphicspath{{figures/}}  % figure PDFs live in figures/ next to this file

\newcommand{\answerYes}[1]{\textcolor{blue}{#1}}
\newcommand{\answerNo}[1]{\textcolor{teal}{#1}}
\newcommand{\answerNA}[1]{\textcolor{gray}{#1}}

\title{How Do Stories Influence Online Conversations?}
\author{ Joel Mire\textsuperscript{\rm 1}, Sophie Wu\textsuperscript{\rm 2}, Karina H. Halevy\textsuperscript{\rm 1}, Jocelyn J. Shen\textsuperscript{\rm 3}
\\Maria Antoniak\textsuperscript{\rm 4}, Steven R. Wilson\textsuperscript{\rm 5}, Andrew Piper\textsuperscript{\rm 6}, Maarten Sap\textsuperscript{\rm 1} 
}

\affiliations{ \textsuperscript{\rm 1}Carnegie Mellon University \quad \textsuperscript{\rm 2}Columbia University \quad \textsuperscript{\rm 3}Google DeepMind\\ \textsuperscript{\rm 4}University of Colorado Boulder\quad \textsuperscript{\rm 5}University of Michigan-Flint\quad \textsuperscript{\rm 6}McGill University}

\begin{document}

\maketitle

\begin{abstract}
How does informal storytelling influence diverse online discourse? Narrative communication has been theorized as a means of persuasion and perspective-taking, yet prior research has mostly relied on lab experiments or narrow observational settings, limiting ecological validity. To address this gap, we conduct a matched observational study of narrative influence on various forms of reader perspective in $25{,}458$ conversations across $48$ online communities, using context-grounded LLM predictions of reader stance, empathy, and integrative reasoning. We further investigate how communicative intent and reader engagement moderate narrative influence. We find that while narrative communication has small positive associations with stance support and, more weakly, empathy in replies, it has a weak negative association with integrative reasoning, and that the heterogeneous storytelling contexts in social media complicate prominent psychological accounts of narrative influence. Altogether, our work advances understanding of narrative influence in naturalistic online settings, while identifying open questions at the intersection of narrative and online discourse.
\end{abstract}

\section{Introduction}
Narrative communication---storytelling---can be a powerful means of shaping beliefs and attitudes and broadening social perspectives. For instance, narrative representations of healthcare-salient information can lead to better retention compared to non-narrative formats \cite{Murphy2013-cl}, and stories can be more effective than facts for bridging interpersonal moral or political differences \cite{Kubin2021-ia}. Furthermore, substantial theoretical and empirical work suggests that narratives can increase receptivity to message attitudes \cite{Slater2002-ei, Moyer-Guse2008-nc, Braddock2016-el} and promote social cognition and perspective-taking \cite{Dodell-Feder2018-fr, Black2021-zq, Dillon2021-na}.

\begin{figure}[t]
\centering
\includegraphics[width=0.9\columnwidth]{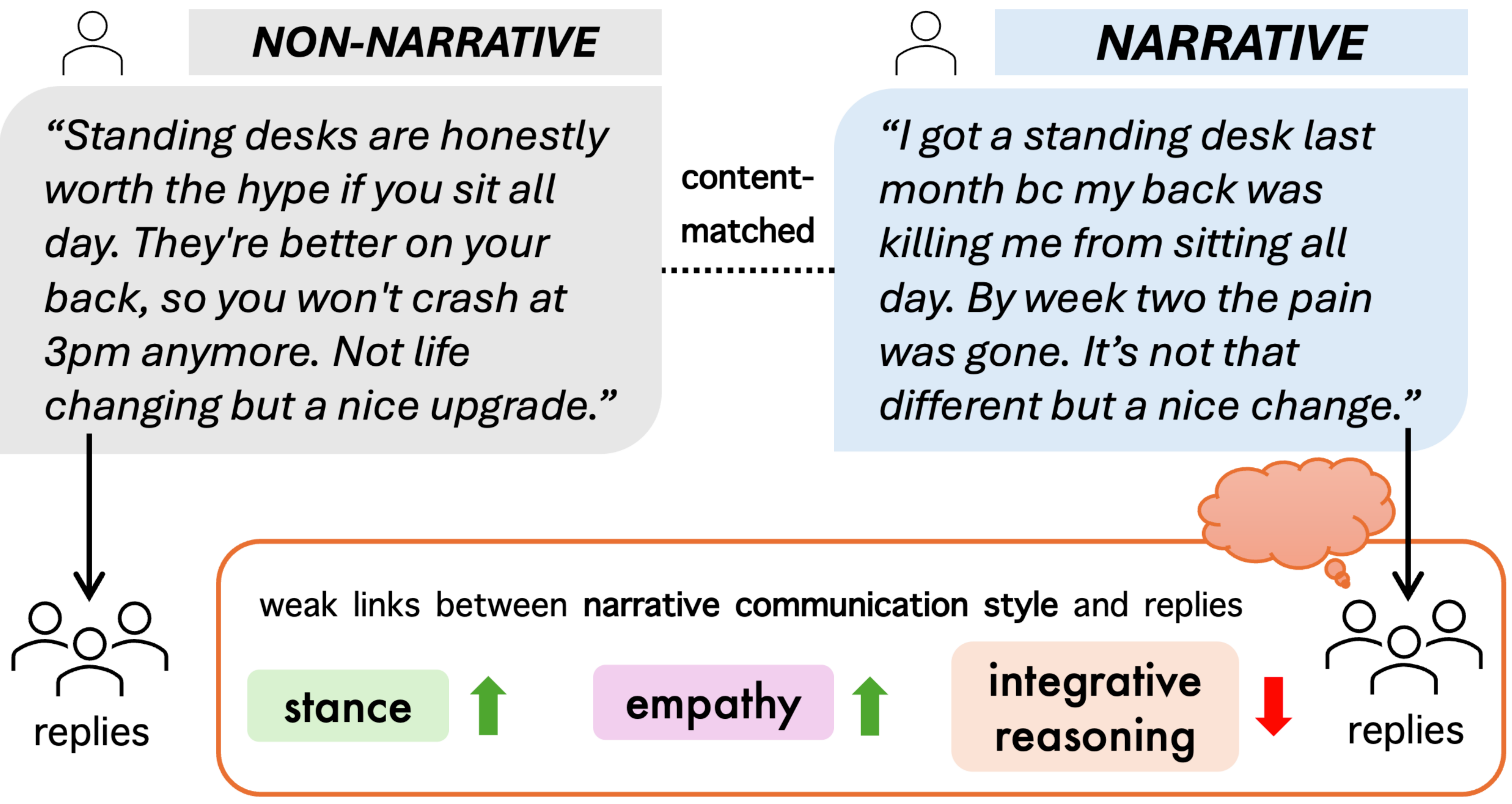}
\caption{We study how narrative communication shapes reader perspectives across Reddit communities.}
\label{fig:overview}
\end{figure}

Yet, while storytelling \textit{can} influence these outcomes in specific contexts, the extent to which it typically \textit{does} in the informal, everyday communication of online platforms is unclear, due in large part to ecological validity limitations in prior work. Most prior works rely on experimental designs using a small set of constructed narratives on a single topic \citep[e.g.,][]{Krause2020-kp, Murphy2011-gt}, while observational work on naturalistic narrative data typically examines one online community or a few closely related in terms of topic or norms \cite{Sara2026-mx, Falk2023-ww, Antoniak2019-ll}. These designs do not adequately account for the diversity of narrative impacts online, where platforms like Reddit are home to 100k+ niche communities with distinct communication ecologies \cite{Lloyd2025-rj}. 

In this work, we seek to address this gap by examining how narrativity affects online conversations, towards resolving lingering ambivalence about whether and how narrative communication enriches online discourse: by some accounts, stories facilitate alignment of readers' attitudes and perspectives with those of a focal character, such as the narrator/protagonist in a first-person story \cite{Cohen2001-ef, Slater2002-ei}, while other accounts cast narratives as a vehicle for seeing and thinking through multiple perspectives \cite{Dillon2021-na}. Does storytelling capture or expand perspective in online conversations? 

To investigate this, we conduct a large-scale matched observational study of how narrative communication relates to reader perspectives, drawing on $N=25{,}458$ conversations from $48$ diverse Reddit communities. We develop large language model (LLM)-based measures of three downstream outcomes --- reader stance, empathy, and broader perspective expansion through integrative reasoning (Fig.~\ref{fig:overview}) --- and use content-matching alongside other techniques to control for key sources of variation between narrative and non-narrative texts. Furthermore, to gain deeper insight into the effects of narrative communication style, we conduct exploratory analyses that disentangle narrativity from communicative intent and stylistic features theorized to boost reader engagement, revealing how these factors interact to shape reader perspectives.

We find that while narrative communication has small positive associations with stance support and, more weakly, empathy in replies, it has a weak negative association with integrative reasoning, and that the heterogeneous storytelling contexts in social media complicate prominent psychological accounts of narrative influence. Our analyses further reveal novel narrative dynamics in informal online discourse: (i) communicative intent plays a larger role than narrativity in shaping reader outcomes, (ii) narrativity slightly dampens negative reactions to overt persuasion, and (iii) stylistic features that drive reader engagement, e.g., subjectivity and suspense, have divergent associations across reader outcomes in ways that complicate prior psychological accounts. Altogether, our work advances understanding of narrative in online communication and its relationship to conversational health, highlighting both the value and limits of treating narrativity as a unified construct, with implications for future narrative research.

\section{Background and Related Work}
\label{sec:related-work}
\subsection{Narrative Persuasion}
\label{sec:rw-narrative-persuasion}
In psychology and communication studies, meta-analytic evidence suggests that narratives can be more persuasive than non-narrative formats \cite{Braddock2016-el}, though results are mixed and highly context-dependent. For example, \citet{Krause2020-kp} show that the persuasive advantage of communicating factual information with narratives depends on the evidential strength of the facts: narratives outperform non-narratives for weak facts but underperform for strong facts. Thus, while stories are often persuasive, their effects remain difficult to predict in untested contexts.

Theoretical accounts of narrative persuasion \cite{Green2000-nv, Slater2002-ei, Moyer-Guse2008-nc, van-Laer2014-vl, Fitzgerald2017-iu} converge on \textit{transportation} --- a state of focused attention, emotional engagement, and mental imagery that creates a sense of presence in the narrative \cite{Green2000-nv, Hakemulder2017-pa} --- as a central mechanism (alongside others, such as character identification): transported readers generate fewer message-critical thoughts, reducing resistance to persuasion \cite{Ratcliff2020-op}, with moderators such as first-person perspective further increasing acceptance of message attitudes \cite{Chen2022-ph}. 

Prior empirical work has mostly consisted of psychology lab experiments using small sets of researcher-constructed narratives. We complement and extend this work through a large-scale, ecologically valid analysis of informal storytelling in online discourse.

\subsection{Narrative and Perspective-Taking}
A parallel line of research examines how narrative shapes perspective-taking and related aspects of social cognition. Research in stylistics and NLP has investigated how various narrative features contribute to empathic responses \cite{Fernandez-Quintanilla2023-tl, Eekhof2023-ci, Shen2024-qc}. Among psychology studies comparing narrative to non-narrative or no-exposure control conditions, reading narratives is generally associated with increased empathy \cite{Bal2013-ol, Johnson2012-hf}, conditional on narrative transportation. Some accounts cast narrative as practice in ``simulation,'' i.e., understanding other minds \cite{Mar2008-pm, Mar2009-yr, Kidd2013-qx, Kidd2019-id, Black2021-zq}. \citet{Dodell-Feder2018-fr}'s meta-analysis concluded that reading fiction has a very small but statistically significant positive effect on people's ability to understand others’ thoughts (mentalizing) and share their emotions.

Extending the idea that narratives support processing complex social information, \citet{Dillon2021-na} argue they can foster more expansive forms of perspective-taking beyond individual characters. Narratives can surface multiple perspectives and support integrative reasoning under some conditions \cite{Niederdeppe2011-ej, Niederdeppe2015-mr}, though this remains underexplored empirically. The forms of perspective-taking that narrative fosters in online conversations, and their implications for online communities, remain open questions.

\subsection{Storytelling in Online Communities}
Storytelling plays a distinctive role online, where platform dynamics and narrative ecologies shape one another. \citet{Page2018-pi} characterizes social media narratives as ``shared stories'': large, distributed narratives collectively constructed and responded to, which spread through processes like narrative contagion \cite{Zhao2024-gr}. Because narrativity mediates truthfulness and identity in distinct ways \cite{Dahlstrom2021-ly}, online storytelling has consequential effects on communities and the information landscape, for good or for bad: driving economic events \cite{Shiller2019-qd}, galvanizing collective action \cite{Pera2024-kq}, contributing to health misinformation \cite{Ganti2023-dw}, and mediating the development of conspiracy theories \cite{Shahsavari2020-ii, Tangherlini2020-gi}.

At a more localized level, researchers have studied why people tell stories and how audiences respond. People use stories to seek advice \cite{Fu2019-tt}, support arguments \cite{Falk2024-pb}, and seek emotional support \cite{Yang2019-we, Progga2023-ko, Adelina2023-pp}, among other purposes.  This work ranges from community-specific analyses \citep[e.g.,][]{Antoniak2019-ll} to community-agnostic approaches that characterize stories via authorial intent and multidimensional reader response \cite{Mire2025-wm}.

Recent work examines links between storytelling, persuasion, and perspective-taking. \citet{Falk2023-ww} finds that solution-oriented stories are more persuasive in argumentation. Evidence from Reddit's \texttt{r/changemyview} community is mixed: two studies find no association between storytelling and persuasiveness \cite{Antoniak2024-ko, Nabhani2025-gy}, while another reports a positive relationship \cite{Sara2026-mx}. \citet{Maia2020-fw} shows that storytelling’s effects on deliberation quality are context-dependent.

\begin{figure*}[t]
    \centering    \includegraphics[width=0.9\textwidth]{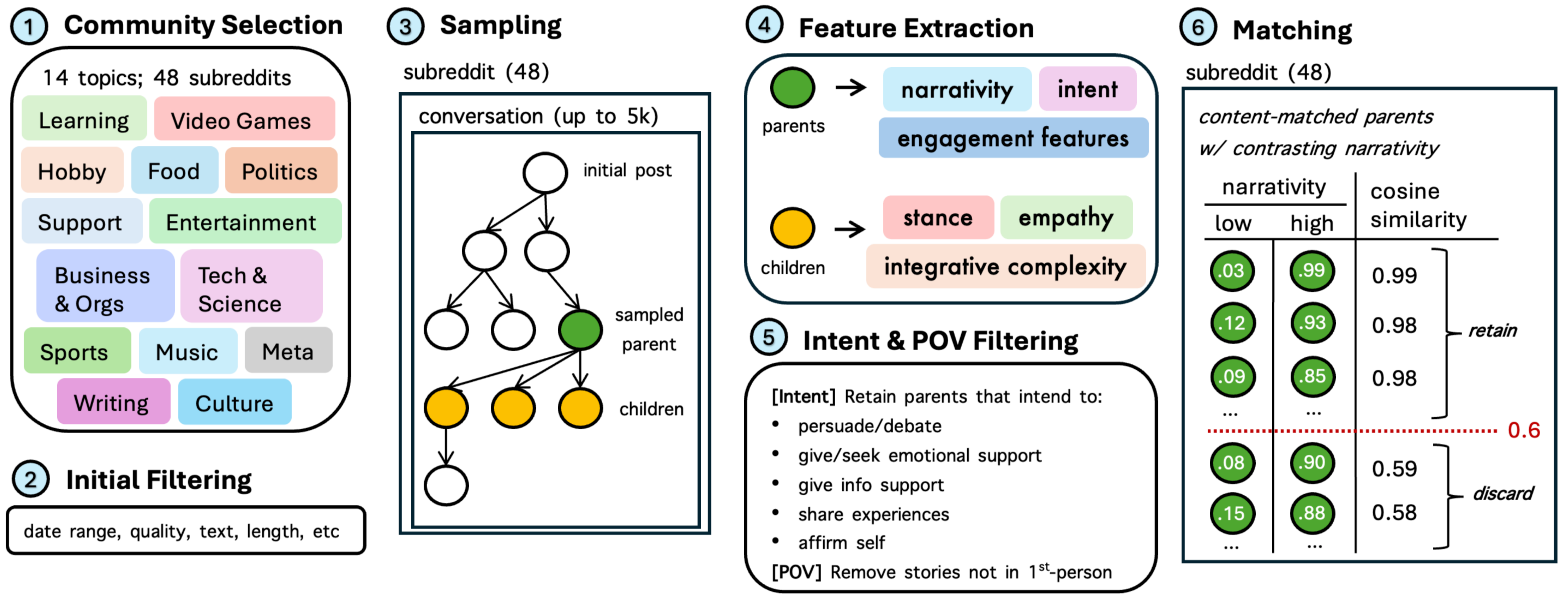}
    \caption{Data Pipeline, consisting of 6 phases: (1) community selection, (2) filtering, (3) sampling, (4) feature extraction, (5) intent and point of view filtering, and (6) matching.}
    \label{fig:data_pipeline}
\end{figure*}

Prior work is limited in the forms of narrative influence examined, community scope, and isolation of causal effects due to confounding. We address these limitations with a multi-community study of narrative influence on multiple forms of reader perspective. Our matched design controls for community, content, and intent, going beyond simple association.

\section{Conceptual Framework}
\label{sec:conceptual-framework}
This section motivates a large-scale study of narrative influence on readers in informal online discourse, addressing practical data challenges and a latent tension between theoretical accounts.

\paragraph{From Persuasion to Stance}
One challenge in observational studies of narrative influence online is the lack of pre- and post-treatment attitude measurements. Fortunately, much of the theoretical and empirical work on narrative persuasion follows from a broader concern with how narratives influence readers' orientation toward message attitudes \cite{Slater2002-ei, Braddock2016-el}. Building on this framing, we study how storytelling influences the propagation of attitudes via the \textit{stance} expressed in replies, which captures valence toward message attitudes independent of prior beliefs.

\paragraph{Perspective Capture vs. Expansion}
Two ideas about narrative influence sit in tension: that narratives shape readers by focalizing attention and reducing critical processing, and that they can foster the integrative reasoning needed to understand issues amid divergent perspectives. As discussed in Sec.~\ref{sec:rw-narrative-persuasion}, accounts of narrative influence emphasize reduced counterarguing via suppression of critical thoughts, which is difficult to reconcile with aspirational accounts of storytelling as enabling effortful reasoning informed by multiple perspectives.

Furthermore, empathy is not unequivocally good: readers extend it more to similar others \cite{Cikara2011-qa, Behler2022-hp}, it can amplify political polarization \cite{Simas2020-fl}, and strong identification with characters can lead to adoption of harmful attitudes \cite{Dal-Cin2007-eg}. These concerns motivate critiques of the Narrative Empathy Altruism Hypothesis (NEAH) --- the idea that narratives induce empathy and thereby prosocial outcomes \cite{Keen2006-wa, Dillon2021-na}. \citet{Dillon2021-na} instead argue that stories' value lies in integrated understanding across perspectives, positioning narratives as vehicles for perspective \textit{expansion} rather than \textit{capture}. However, expansion requires the effortful processing that reduced-counterarguing accounts suggest narratives discourage. We aim to investigate this tension --- whether everyday storytelling tends toward perspective capture or expansion --- as a step toward better understanding how narrative shapes discourse in online communities.

\paragraph{Research Questions and Hypotheses}
Our primary research question is: Does the degree of narrativity in a conversational utterance influence [A] stance, [B] empathy, and [C] broader perspective expansion in replies? Because narrative engagement is theorized to suppress counterattitudinal thoughts and draw readers into the protagonist's viewpoint, we hypothesize that utterance narrativity positively affects stance and empathy toward the speaker. Conversely, we do not expect a positive effect on integrative complexity because suppression of critical thoughts and overemphasis on a single perspective do not seem conducive to effortful, nuanced consideration of multiple perspectives.

\section{Data}
\label{sec:data}
To support robust analysis of narrative effects in informal conversation, we source data from diverse communities on Reddit, a social media platform where users organize themselves into topically and normatively varied sub-communities known as subreddits. Each subreddit consists of hierarchical conversations composed of a post and nested comments. We refer to any utterance with 1+ comments as a \textit{parent} and those direct comments as its \textit{children}. We obtain Reddit posts, comments, and metadata from public data on AcademicTorrents\footnote{\url{https://academictorrents.com/}}. We process the data in six stages, shown in Fig. \ref{fig:data_pipeline}.

\paragraph{1. Community Selection} Using topic labels from prior work \cite{Fiesler2018-jr, Lloyd2025-rj}, we manually select 2--5 subreddits per topic, aiming for representation across different community sizes, topics, norms, and interaction styles (see App.~\ref{app:community-selection} for full selection criteria). This yields 48 subreddits across 14 topics, spanning learning (\texttt{r/explainlikeimfive}, \texttt{r/changemyview}), support (\texttt{r/offmychest}, \texttt{r/ForeverAlone}), and entertainment (\texttt{r/BravoRealHousewives}, \texttt{r/Letterboxd}); see App.~\ref{app:dataset-statistics} for the full list.

\paragraph{2. Initial Filtering} We retain posts and comments from \texttt{Oct 1 2022}--\texttt{Mar 31 2023}, excluding non-text submissions and removed/edited content. See App.~\ref{app:filtering} for details.

\paragraph{3. Sampling} Our sampling unit is a conversational subgraph: a focal parent utterance (either comment or post) and its children. To simplify statistical modeling, we enforce independence at the level of parent speaker ID and conversation ID through global uniqueness constraints. We sample min(candidates, $5000$) subgraphs per subreddit.

\paragraph{4. Feature Extraction} We compute distinct measures (defined in Sec.~\ref{sec:constructs-and-measures}) for parent and child utterances to support analyses of how parent narrativity impacts downstream conversation. 

\paragraph{5. Intent and Point of View Filtering} Not all Reddit posts present viewpoints that invite stance- or perspective-taking, such as simple information requests. Using a communicative intent classifier (detailed in Sec.~\ref{ssec:parent-measures}), we identify a subset of communicative goals that implicitly do invite such engagement (listed in Fig.~\ref{fig:data_pipeline}) and filter out other parents. Additionally, since point of view shapes narrative impact \cite{Hartung2016-eb}, we remove high-narrativity parents that are not told in the first person (App.~\ref{app:pov-filtering}).

\paragraph{6. Matching} We perform content-based matching to reduce confounds between high- and low-narrativity parents. Using \texttt{Qwen3-Embedding-0.6B} \cite{Zhang2025-rt}, we embed all parents and split them by our narrativity measure (defined in Sec.~\ref{sec:constructs-and-measures}; $0.5$ threshold). We then compute cosine similarity and greedily match each high-narrativity parent to its most similar low-narrativity counterpart without replacement, discarding pairs below $0.6$ similarity. This yields a paired set of parents that have high semantic similarity but differ in their levels of narrativity,\footnote{mean narrativity difference among pairs: $0.79 \pm 0.16$ SD.} to reduce confounding by content. Pairs may span subreddits.

The unmatched dataset consists of $N=94{,}817$ parents ($327{,}634$ children); the content-matched dataset has size $25{,}458$ ($78{,}119$ children). See App.~\ref{app:dataset-statistics} for additional dataset details and statistics.

\section{Constructs and Measures}
\label{sec:constructs-and-measures}
We define and operationalize constructs to study the impact of narrativity and related factors in online conversations. We first describe measures taken at the parent level, followed by the child level.

\subsection{Parent Measures}
\label{ssec:parent-measures}

\paragraph{Narrativity} We adopt \textsc{StorySeeker}'s minimalist definition of a story as ``a sequence of events involving one or more people'' \citep{Antoniak2024-ko}. Following recent calls to treat narrativity as a scaled rather than binary variable \cite{Piper2022-us, Sara2026-mx}, we use the \textsc{StorySeeker} classifier's predicted probability that a text contains a story as a continuous measure of narrativity \cite{Antoniak2024-ko}. The model is trained on diverse subreddit data, making it well-suited for our setting. 

\paragraph{Intent} refers to the communicative goal of an utterance \cite{Austin1975-bt}, capturing a key aspect of context that shapes both a speaker’s choice to tell a story and a reader’s response. In our work, we operationalize intent using the ``overall goal'' dimension from \citet{Mire2025-wm}’s \textsc{SocialStoryFrames}, which classifies the communicative intent of Reddit posts and comments into one or more of $9$ categories, such as \texttt{persuade\_debate} or \texttt{request\_emotional\_support}. 

\paragraph{Textual Correlates of Reader Engagement} 
Utterances differ in how \textit{engaging} they are. Drawing partly from \citet{Busselle2009-on}, we define reader engagement via two mechanisms theorized to increase receptivity to message attitudes and perspective-taking: absorption and identification. We measure four related textual features. Three contribute to \textit{narrative absorption} \cite{Green2000-nv}: (i) \textit{emotional intensity} \cite{Shen2024-qc}, ranging from detached to vivid emotional expression; (ii) \textit{suspense}, which withholds information about anticipated future events; and (iii) \textit{curiosity}, which withholds information about under-described past situations \cite{sternberg_how_2001, Bilandzic2019-jo}. A fourth, (iv) \textit{subjectivity}, spans ostensibly objective language to language foregrounding interpretation and personal experience, and relates to identification \cite{Wiebe2004-ru, van-Krieken2017-ce}. 
We measure \textit{suspense} and \textit{curiosity} via \citet{Sara2026-mx}'s narrative-agnostic \textsc{ARGUS} models trained on Reddit data, and predict \textit{emotional intensity} and \textit{subjectivity} on 4-point scales with \texttt{Qwen3.5-9B}\footnote{\url{https://huggingface.co/Qwen/Qwen3.5-9B}. For inference, we use temperature $1.0$ with thinking-mode disabled.}, a strong open-weight model suitable for our scale and compute budget. See App.~\ref{app:prompt-templates} for prompts.

\subsection{Child Measures}
We use three main measures for child utterances, each extracted using an LLM Likert scale predictor with \texttt{Qwen3.5-9B}. See App. \ref{app:prompt-templates} for the prompts. 

\paragraph{Stance} is the argumentative orientation (support, counter, or neutral) toward the attitude(s) explicitly or implicitly encoded in a parent utterance.

\paragraph{Empathy} We adopt \citet{Zaki2012-mc}'s empathy definition, comprising affective (vicarious experience and sympathy) and cognitive (mentalizing) components. We measure the child's empathy toward the speaker of the parent utterance, including first-person narrators in personal narratives. We operationalize empathy using a 5-point scale ranging from anti-empathetic behavior (undermining the target) to empathetic concern; the highest score requires both cognitive and affective empathy.

\paragraph{Integrative Complexity (IC)} is an established social-psychology measure \cite{Suedfeld1992-ts} capturing the degree to which an interlocutor perceives and effortfully considers alternative perspectives on a topic, then integrates them through elaboration, comparative analysis, synthesis, or explanatory reasoning. Our prompt is derived from existing annotation manuals and follows a 7-point scale \cite{Baker-Brown1990-vq, Baker-Brown1992-gq}.

\begin{table}[t]
\centering
\small
\begin{tabular}{lrrrrr}
\toprule
& $\kappa$ & $\rho$ & $\tau$ & MAE & RMSE \\
\midrule
\multicolumn{6}{l}{\textit{Child-level}} \\
\enspace Stance & 0.69 & 0.71 & 0.67 & 0.36 & 0.69 \\
\enspace Empathy & 0.61 & 0.56 & 0.53 & 0.38 & 0.69 \\
\enspace IC & 0.60 & 0.65 & 0.58 & 0.62 & 1.03 \\
\multicolumn{6}{l}{\textit{Parent-level}} \\
\enspace Emo. Intensity & 0.72 & 0.71 & 0.68 & 0.25 & 0.50 \\
\enspace Subjectivity & 0.76 & 0.75 & 0.71 & 0.30 & 0.55 \\
\bottomrule
\end{tabular}
\caption{\texttt{Qwen3.5-9B} agreement with $N=100$ human annotations for ordinal parent and child measures. We report Cohen's $\kappa$ (quadratic-weighted), Spearman's $\rho$, Kendall's $\tau$, MAE, and RMSE. Macro F1 for stance is 0.67.}
\label{tab:metric_validation_qwen}
\end{table}

\subsection{Validation}
\label{sec:validation}
We validate the model-based metrics through human annotation. Two authors independently annotated $N=90$ entries per measure using a shared codebook following an initial calibration round. We report inter-annotator agreement between the human annotators in Table \ref{tab:metric_validation_iaa} in App. \ref{app:iaa}. Agreement across measures was moderate to substantial ($0.55$--$0.67$), supporting the reliability of the annotation scheme given the inherent task subjectivity.

We then evaluate \texttt{Qwen3.5-9B} against the first author's $N=100$ reference annotations (Table \ref{tab:metric_validation_qwen}). Across measures, the model achieves substantial agreement with human annotations ($\kappa$: $0.60$--$0.76$), with moderate to strong rank correlations ($\rho$: $0.56$--$0.75$).\footnote{We additionally compare our integrative complexity measure to AutoIC, an existing automatic metric, in App. \ref{app:autoic}.} Together, these results support the validity of the proposed measures for subsequent analyses.

\section{Modeling and Results}
\label{sec:modeling}

\subsection{Narrativity and Conversational Outcomes}
To estimate how parent narrativity relates to child outcomes, we fit mixed-effects linear regressions separately for stance, empathy, and integrative complexity. Our primary specification uses the content-matched dataset and includes random effects for subreddit ID and matched-pair ID. We let both the intercept and the narrativity coefficient vary by subreddit, since community norms, topics, and interaction styles may lead to differences not only in baseline outcomes but in how readers respond to storytelling. Matching also gives us pairs of parents that discuss similar content but differ in narrativity, and a random intercept per pair accounts for this shared content:

\begin{equation}
\begin{split}
\overline{\mathit{y}_c} \sim{} & \mathit{narr}_{p} + \mathit{len}_{p} + \mathit{isPost}_{p} \\
  & + (1 + \mathit{narr}_{p} \mid \mathit{sub}) + (1 \mid \mathit{pair})
\end{split}
\end{equation}

Subscripts $p$ and $c$ denote parent and child utterances, and
$\overline{\mathit{y}_c}$ is the mean outcome across the child utterances of a given parent; $y$ is fit separately for our three response variables (stance, empathy, integrative complexity). We also include a fixed effect for whether the parent utterance is the initial post in a conversation, as initial posts may systematically elicit different types of replies than nested utterances do.

To further contextualize the influence of narrativity in conversations, we also report an unmatched specification using the same fixed effects and subreddit random effects, but without the pair-level term, which is undefined outside the matched data (\textit{post controls}), and a matched specification additionally controlling for binary variables for each of the 6 intent categories in our data (\textit{intent controls}). App.~\ref{app:pair-fe} checks the content-matched results using only within-pair differences.

We log-transform length variables prior to standardization and $z$-score all continuous variables, including the outcomes, so coefficients are interpretable in standard-deviation (SD) units. Because our large
samples make even very small associations significant, we focus on interpreting the standardized $\beta$ coefficients, flagging $p$-values only when a result is \textit{not} significant at $\alpha=0.05$.

\begin{figure}[t]
    \centering
    \includegraphics[width=\linewidth]{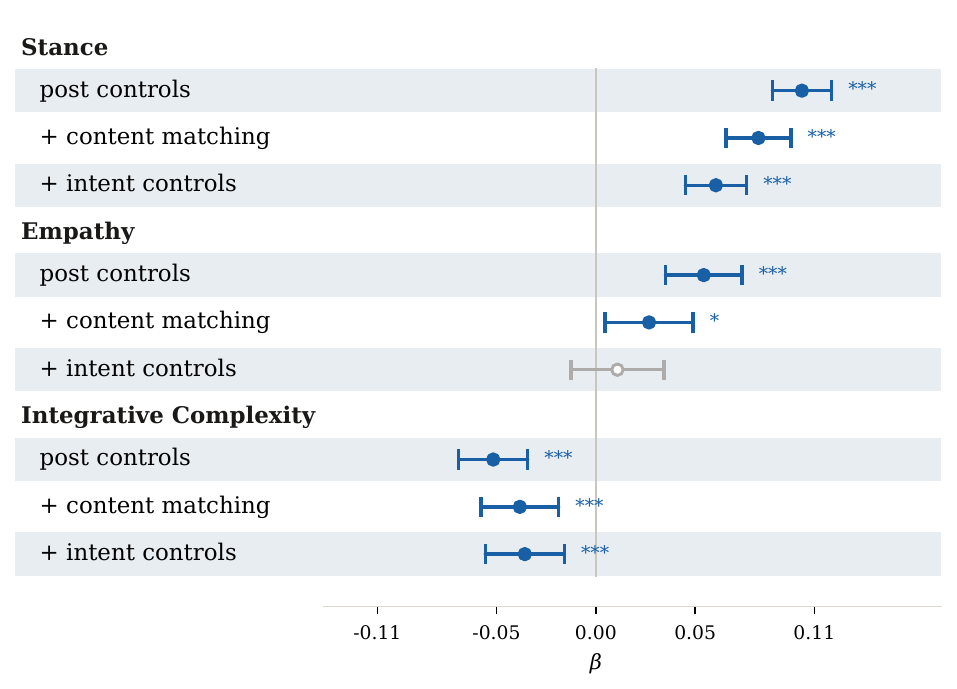}
    \caption{Associations of parent narrativity with mean child stance, empathy, and integrative complexity, under varying levels of controls for text length, content, and intent. $^{*}p<.05$, $^{**}p<.01$, $^{***}p<.001$. Error bars show 95\% CIs. We caution against direct comparisons of effect sizes across model/dataset specifications (rows).}
\label{fig:storyseeker_main_results_grouped}
\end{figure}

\paragraph{Narrativity is associated with more supportive stances.}
Parent narrativity has a small positive association with mean child stance (Fig.~\ref{fig:storyseeker_main_results_grouped}, top). Under content matching, a $1$-SD increase in parent narrativity predicts a $0.08$-SD increase in child stance, with similar estimates in the unmatched ($0.10$) and intent-controlled ($0.06$) settings, suggesting the association is not fully explained by length, content, or intent. These results are directionally consistent with previous meta-analyses on the influence of narratives on attitudes (i.e., stance) \cite{Braddock2016-el}. 

\paragraph{Narrativity is weakly positively associated with empathy, but weakly negatively associated with integrative complexity.}
Parent narrativity has a very small positive association with mean child empathy (Fig.~\ref{fig:storyseeker_main_results_grouped}, mid). A $1$-SD increase in parent narrativity predicts an increase in child empathy of $0.03$ SD (content-matching), with estimates of $0.05$ SD in the unmatched setting and $0.01$ SD (n.s.) in the intent-controlled setting. In contrast, parent narrativity has a small negative association with mean child integrative complexity (Fig.~\ref{fig:storyseeker_main_results_grouped}, bottom): under content matching, a $1$-SD increase predicts a $0.04$-SD decrease, with estimates shifting only slightly across specifications. While effects for empathy and IC are very small, the directional contrast is notable: parent narrativity is weakly positively associated with empathy toward the parent, yet weakly negatively associated with integrative complexity.

Moreover, since the $0.6$ cosine similarity matching threshold could be set higher or lower, we conduct a sensitivity analysis in App.~\ref{app:sensitivity-analysis}
and find that the results generally hold across all child response variables under stricter and looser matching, although empathy is n.s. at the stricter thresholds.

\begin{table}[t]
\centering
\small
\begin{tabular}{lccc}
\toprule
Narrativity Measure & Stance & Empathy & IC \\
\midrule
\cellcolor{gray!20}\textsc{StorySeeker} (ref.) & \cellcolor{gray!20}$0.08^{***}$ & \cellcolor{gray!20}$0.03^{*}$ & \cellcolor{gray!20}$-0.04^{***}$ \\
\textsc{ArgusStory} & \cellcolor{green!35}$0.12^{***}$ & \cellcolor{green!35}$0.08^{***}$ & \cellcolor{green!35}$-0.06^{***}$ \\
\textsc{PersonalStory} & \cellcolor{green!35}$0.12^{***}$ & \cellcolor{green!35}$0.07^{***}$ & \cellcolor{green!12}$-0.02^{}$ \\
\textsc{NarraBERT} & \cellcolor{green!35}$0.07^{***}$ & \cellcolor{green!12}$0.02^{}$ & \cellcolor{green!35}$-0.07^{***}$ \\
\bottomrule
\end{tabular}
\caption{Coefficients ($\beta$) for each narrativity measure in the content-matched model. $^{*}p<.05$, $^{**}p<.01$, $^{***}p<.001$. Shading denotes agreement with the reference measure, \textsc{StorySeeker} (gray). Light green indicates directional (i.e., sign) agreement with reference despite divergence in statistical significance. Dark green indicates that the coefficient matches the reference in both sign and significance.}
\label{tab:agreement-narrativity}
\end{table}

\paragraph{The observed weak associations of narrativity are generally consistent across alternative narrativity measures.}
To evaluate the robustness of our results under different definitions of narrativity, we report content-matched results for three alternative narrativity measures --- \textsc{ArgusStory} \cite{Sara2026-mx}, the Perspective API's \textsc{PersonalStory} attribute \cite{perspective-api}, and an adapted version of \textsc{NarraBERT} \cite{Johnson2026-zj}. \textsc{NarraBERT}, for instance, is based on a rich multi-dimensional definition of narrativity (based on agency, world-making, and event sequencing) that complements \textsc{StorySeeker}'s minimalist definition. See App.~\ref{app:alt-narr-measures} for additional details about the alternative narrativity measures. As shown in Table~\ref{tab:agreement-narrativity}, narrativity is consistently positively associated with stance support in child comments across all three measures (\textsc{ArgusStory} $0.12$, \textsc{PersonalStory} $0.12$, \textsc{NarraBERT} $0.07$). For empathy, the associations are likewise directionally positive, but small and variable ($0.08$, $0.07$, $0.02$ n.s., respectively). For IC, the negative directional trends hold, with similarly small and variable effects ($-0.06$, $-0.02$ n.s., $-0.07$).

\paragraph{The small associations of narrativity are not explained by large, opposing associations in different subreddits.}
Across all three outcomes, the variation of the slope coefficient for narrativity across subreddits ($SD = 0.03$, $0.05$, and $0.04$ for stance, empathy, and IC) is small in absolute terms. If the effects of narrativity were strong but spread across a wide range of effect sizes---whether opposing in sign or substantially differing in magnitude---we would expect much more variation in the slope than we observe. Since the average associations with empathy and IC are themselves very small, they may still be slightly positive in some subreddits and slightly negative in others. For stance, however, the estimated association is positive in every subreddit (see App. Fig.~\ref{fig:subreddit_effects} for the breakdown of subreddit narrativity slopes across outcomes). We conclude that the small main effects are not obscuring wide-ranging subreddit-specific effects. Rather, narrativity is weakly associated with the child outcomes \textit{within} subreddits, not only on average.

\subsection{(Con)textual Factors That Shape Responses}
To better understand reader perspectives in online conversations, we examine how textual features linked to engagement and contextual factors such as communicative intent shape reader outcomes, and whether narrativity moderates these effects. We use mixed-effects linear regression of the form:

\begin{equation}
\begin{split}
\overline{\mathit{y}_c} \sim{} & (\textbf{x}_p) * \mathit{narr}_{p} + \mathit{len}_{p} + \mathit{isPost}_{p} \\
  & + (1 + \mathit{narr}_{p} \mid \mathit{sub}) + (1 \mid \mathit{pair})
\end{split}
\end{equation}

where $\textbf{x}_p$ stands for the analysis-dependent set of jointly modeled (i) engagement variables or (ii) intent variables. We fit the models on the content-matched data to assess main and interaction effects.

\begin{figure}[t]
    \centering
    \includegraphics[width=0.8\linewidth]{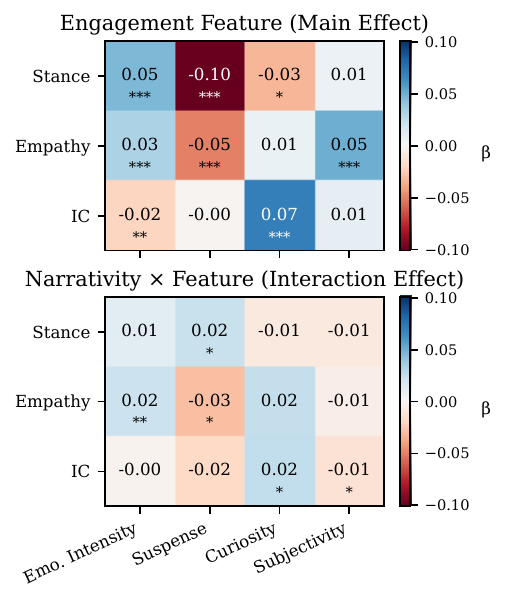}
    \caption{Associations of parent textual engagement features (columns) with mean child responses (rows) on the content-matched dataset.}
    \label{fig:engagement_heatmaps}
\end{figure}

\paragraph{Reader engagement has divergent associations across engagement mechanisms and child responses, with little moderation by narrativity.}
As shown in Fig. \ref{fig:engagement_heatmaps} (top heatmap), engagement features diverge in how they relate to child responses: no feature exhibits significant associations with all three responses in the same direction. Parent emotional intensity is positively but weakly associated with mean child stance support ($0.05$) and empathy ($0.03$), but negatively with IC ($-0.02$). Suspense and curiosity --- two features that withhold information in different ways --- are both negatively associated with stance support ($-0.10$ and $-0.03$), yet they diverge elsewhere: suspense is negatively associated with empathy, while curiosity is significantly and positively associated with IC ($0.07$). Parent subjectivity, meanwhile, is significantly associated with higher child empathy ($0.05$), consistent with the idea that subjective framing increases child identification with the parent.

The bottom heatmap shows whether narrativity moderates these effects. Interaction effects are consistently small ($|\beta| \leq 0.03$), suggesting that some reader engagement mechanisms largely operate independently of narrative status.

\begin{figure}[t]
    \centering
    \includegraphics[width=0.95\linewidth]{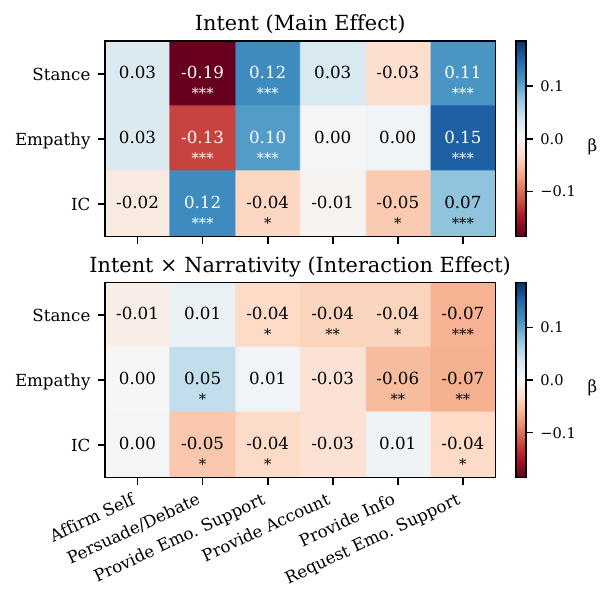}
    \caption{Associations of parent communicative intents with mean child responses on the content-matched dataset.}
    \label{fig:intent_heatmaps}
\end{figure}

\paragraph{The associations of parent intent differ considerably across child response variables, and narrativity moderates these associations.}
The intent of a parent utterance plays an important role in the responses it receives (Fig.~\ref{fig:intent_heatmaps}, top). The substantial variation across intents and response variables suggests that audience responses are calibrated to implicit conversational norms. For instance, overt persuasion is associated with higher IC ($0.12$) but lower stance support ($-0.19$) and empathy ($-0.13$). In contrast, providing or requesting emotional support is associated with higher stance support ($0.12$, $0.11$) and empathy ($0.10$, $0.15$) with divergent effects on IC ($-0.04$, $0.07$).

We focus on four interesting cases of narrative moderation (Fig.~\ref{fig:intent_heatmaps}, bottom). First, while overt persuasive intent is negatively associated with mean child empathy, narrativity slightly dampens this trend: the empathy penalty attached to persuasive intent is $0.05$ SD smaller for parents $1$ SD higher in narrativity. Second, narrativity also dampens the positive association between overt persuasion and IC ($-0.05$), consistent with accounts that narratives can reduce critical engagement (Sec.~\ref{sec:conceptual-framework}). Third, when the intent is simply to share one's experience, narrativity weakens the association between that intent and stance support ($-0.04$), counterintuitively suggesting that a highly narrative style does less to elicit agreement for such accounts. Qualitative analysis suggests that low-narrativity accounts foreground identity statements and present-progressive constructions, whereas high-narrativity accounts frame experiences as discrete past events; audiences may read the former as a more stable and less circumstantial basis of evidence, lending greater credibility to the parent. Fourth, although requesting emotional support is positively associated with all three responses, narrativity dampens these associations, especially for stance ($-0.07$) and empathy ($-0.07$). One potential explanation is that platform norms make audiences broadly supportive of emotional support requests, while narrative detail---often of the complex, ambiguous interpersonal situations that drive discussion in subreddits such as \texttt{r/AITAH}, \texttt{r/offmychest}, and \texttt{r/unpopularopinion}---gives readers more to scrutinize, perhaps leading to less automatic stance support or empathy.

\section{Discussion and Conclusion}
\label{sec:discussion}
This discussion contextualizes our findings and their implications for computational social scientists and narrative research more broadly.

\paragraph{Established associations of narrativity with attitudes and empathy generalize to Reddit, albeit weakly.}
We found that across narrativity measures, narrativity is positively associated with supportive stances in replies. A similar but weaker trend holds for empathy. These results are directionally consistent with previous meta-analyses \cite{Braddock2016-el, Dodell-Feder2018-fr}. They also bolster the affirmative case for narrative influence on reader attitudes amid a recent set of mixed results on \texttt{r/changemyview} \cite{Antoniak2024-ko, Nabhani2025-gy, Sara2026-mx}, and represent the first large-scale, quasi-experimental evidence of these effects across diverse online communities.

\paragraph{Narrative reception follows broadly shared trends across communities.}
Despite a few outlier subreddits, narrativity's associations with reader responses are broadly similar across communities: the association with stance is positive in every subreddit, and those with empathy and IC are small nearly everywhere (Sec.~\ref{sec:modeling}; App.~\ref{app:additional-results}). While there is established variation in narrative practices and reception across communities \cite{Antoniak2024-ko, Mire2025-wm}, and individual readers differ in how they respond to stories \cite{Mazzocco2010-fn}, narrative reception is not highly idiosyncratic, at least at the community level. This may reflect the general cognitive and psychological mechanisms at play (Sec.~\ref{sec:related-work}), as well as the fact that the stories in our data are, for the most part, told to fellow community members; narrative reception across greater sociodemographic or experiential differences may diverge more \cite{Hou2026-yp, Gerrig2011-lk}.

\paragraph{Online storytelling involves pragmatic and normative dynamics overlooked by existing paradigms.}
Beyond the main effects of narrativity on reader perspectives, our exploratory analyses highlight that textual features associated with reader engagement and especially parent communicative intent are instrumental in shaping replies. Furthermore, while narrativity moderates a subset of these effects, its role is comparatively small. This has two implications. First, it cautions against the uncritical presumption of the importance of narrative compared to non-narratives. Relatedly, it motivates multi-dimensional characterizations of narrativity (e.g., \citet{Piper2022-us}'s definition based on event sequencing, agency, and world-making) and studying the differential impacts of narrative subtypes or rhetorical strategies (e.g., \citet{Falk2024-pb}'s analysis of argumentative strategies on Reddit). Second, it suggests the value of more research on narrative comprehension and effects through the lens of general cognitive mechanisms \cite{graesser_constructing_1994, Slater2002-ei, Moyer-Guse2008-nc}, which may facilitate comparative analyses of when and how storytelling makes a difference online and offline.

Furthermore, our reader engagement analyses complicate accounts of how absorption and identification shape reader responses. Prior work assumes that greater engagement yields greater narrative influence or perspective focalization, but we find these effects vary across response types. We would expect subjectivity, a factor associated with identification, to lead children to adopt the speaker's goals; instead, it registers on empathy alone, with no positive effect on stance support. Likewise, suspense and curiosity are typically understood as contributing to narrative absorption \cite{Bilandzic2019-jo}, which promotes adoption of message attitudes, yet both are negatively associated with stance support (suspense especially so). Thus, some structural devices typically thought to deepen absorption may instead undercut attitude propagation online, perhaps reflecting a Reddit-specific ethos of forthrightness, where withholding information is not the best strategy for eliciting agreement. We caution, however, against treating ``online storytelling'' as a single mode; \citet{van-Laer2018-th}, for example, found that dramatic event sequencing \textit{increased} engagement on TripAdvisor.

\paragraph{Toward identifying and transcending the risks of narrative-driven perspective capture.}
Our results do not fully resolve whether narrative captures or expands reader perspectives, but lean more toward the capture account: stories are associated with higher stance support and slightly higher empathy, slightly soften the empathy cost of (unpopular) overt persuasion, and are negatively associated with IC. However, the lack of a larger positive association with empathy or a larger negative association with IC, as well as our finding that narrativity can dampen the positive relationship between emotional support requests and stance support and empathy in replies, cautions against a strong conclusion. The latter finding suggests that stories do not always draw readers into the storyteller's perspective, which raises a question for future work: when do readers scrutinize a storyteller rather than identify with them, and how do community norms shape this?

Furthermore, even if narrativity is not generally a vehicle for integrative reasoning, it may be in particular practices or contexts \cite{Dillon2021-na}, and perspective-taking toward a single person can bridge differences depending on the storyteller-listener configuration \cite{Kubin2021-ia, Kalla2023-gm}. Because stories are ineluctably connected with social sensemaking \cite{Mar2008-pm, Antoniak2019-ll}, further research to identify and support constructive narrative practices is important. How can we better model the ways in which narrative contexts deepen, or lead to shallower, reasoning? For instance, what narrative strategies lead to high IC in replies? We offer preliminary qualitative insights in App. \ref{app:qual-ic} but emphasize this as an open area for future work.

\section{Limitations}
\label{sec:limitations}
There are important limitations to our work. First, our measures are imperfect and partly reflect subjective perception, as indicated by moderate IAA among authors for some constructs. Relatedly, the model-based metrics are imperfect. Annotation and/or measurement errors could therefore introduce subtle systematic biases that shift the magnitude of the effects observed in our analyses, though our validation procedures mitigate this concern to some extent. Such errors could also differ between replies to stories and non-stories (e.g., if empathy toward a first-person narrator is easier to recognize).

Second, naive associations between narrative features and outcomes are vulnerable to confounding. We mitigate this by controlling for several key potential confounds --- such as subreddit, text length, content, post vs. comment status, and intent --- but matching is imperfect and unobserved confounders may remain. Our design does not reach the standard of a randomized controlled trial and thus cannot fully justify causal claims. 

Third, although our design is informed by theoretical accounts of how narratives influence outcomes such as stance and perspective-taking (e.g., via narrative transportation), we do not test these mechanisms through statistical mediation analyses.

Fourth, our observational study focused on immediate conversational effects of narrativity among readers who chose to reply and whose comments were not removed (App.~\ref{app:participation}); a randomized experiment that measures narrative reception for all readers could avoid this selection. Moreover, immediate effects are not the only lens worth taking. Sustained exposure to fiction or other narrative ecologies may cultivate social cognition \cite{Black2021-zq}. This underscores the value of longitudinal research on narrative effects in addition to the more short-term effects explored in our work.

Finally, our analysis is limited to English-language subreddits; the patterns we observe may not generalize to other languages or platforms.

\section*{Ethical Statement}
\label{sec:ethical-considerations}
We analyze the data solely for research purposes and release only the post and comment IDs needed to reconstruct the full Reddit datasets, withholding raw content and personally identifiable information so that users retain control over their posts. We did not seek consent from the original authors of posts or comments in the dataset. Given the scale of the dataset and the pseudonymization of speaker IDs, obtaining consent from individual authors would be impractical and, in many cases, infeasible. We also note one potential misuse: our finding that stories appear to elicit stance support could be exploited to manipulate users into favorable reactions.

\section*{Acknowledgments}
We used LLMs for copyediting, summarization, and critical scrutiny of sections of the manuscript. We used coding assistants throughout development to generate first drafts of boilerplate code and for iterative refinement of the code implementation against our human-authored research and software design plans. We also used chatbots to discover relevant work not identified through other search methods. We take full responsibility for the content of the manuscript.

This research was in part supported by the Defense Advanced Research Projects Agency (DARPA) under Contract No. 140D0426C0023. The views, opinions, and/or findings expressed are those of the author(s) and should not be interpreted as representing the official views or policies of the Department of Defense or the U.S. Government. This work was also in part funded by the National Institute of Standards and Technology (ROR: 05xpvk416) under Federal Award ID Number 60NANB24D231 and Carnegie Mellon University (ROR: 05x2bcf33) AI Measurement Science and Engineering Center (AIMSEC). We declare no competing interests.

\bibliography{aaai2027}

\subsection{Checklist}

\begin{enumerate}

\item For most authors...
\begin{enumerate}
    \item  Would answering this research question advance science without violating social contracts, such as violating privacy norms, perpetuating unfair profiling, exacerbating the socio-economic divide, or implying disrespect to societies or cultures?
    \answerYes{Yes, it would advance understanding of online conversational dynamics.}
  \item Do your main claims in the abstract and introduction accurately reflect the paper's contributions and scope?
    \answerYes{Yes.}
   \item Do you clarify how the proposed methodological approach is appropriate for the claims made? 
    \answerYes{Yes, see Sections \ref{sec:conceptual-framework}, \ref{sec:constructs-and-measures}, and \ref{sec:modeling}.}
   \item Do you clarify what are possible artifacts in the data used, given population-specific distributions?
    \answerYes{Yes, we thoroughly describe the data pipeline in Section \ref{sec:data} and App. \ref{app:dataset-details-all}; see also Section \ref{sec:limitations}.}
  \item Did you describe the limitations of your work?
    \answerYes{Yes, see Section \ref{sec:limitations}.}
  \item Did you discuss any potential negative societal impacts of your work?
    \answerYes{Yes, see the ``Ethical Statement'' section.}
      \item Did you discuss any potential misuse of your work?
    \answerYes{Yes, see the ``Ethical Statement'' section.}
    \item Did you describe steps taken to prevent or mitigate potential negative outcomes of the research, such as data and model documentation, data anonymization, responsible release, access control, and the reproducibility of findings?
    \answerYes{Yes, see the ``Ethical Statement'' section and App.~\ref{app:release}.}
  \item Have you read the ethics review guidelines and ensured that your paper conforms to them?
    \answerYes{Yes.}
\end{enumerate}

\item Additionally, if your study involves hypotheses testing...
\begin{enumerate}
  \item Did you clearly state the assumptions underlying all theoretical results?
    \answerYes{Yes, see Sections \ref{sec:related-work} and \ref{sec:conceptual-framework}.}
  \item Have you provided justifications for all theoretical results?
    \answerYes{Yes, see Section \ref{sec:modeling}.}
  \item Did you discuss competing hypotheses or theories that might challenge or complement your theoretical results?
    \answerYes{Yes, see Sections \ref{sec:related-work} and \ref{sec:discussion}.}
  \item Have you considered alternative mechanisms or explanations that might account for the same outcomes observed in your study?
    \answerYes{Yes, see Sections \ref{sec:related-work}, \ref{sec:discussion}, and \ref{sec:limitations}, and App.~\ref{app:pair-fe} and~\ref{app:participation}.}
  \item Did you address potential biases or limitations in your theoretical framework?
    \answerYes{Yes, see Sections \ref{sec:conceptual-framework} and \ref{sec:discussion}.}
  \item Have you related your theoretical results to the existing literature in social science?
    \answerYes{Yes, see Section \ref{sec:discussion}.}
  \item Did you discuss the implications of your theoretical results for policy, practice, or further research in the social science domain?
    \answerYes{Yes, see Section \ref{sec:discussion}.}
\end{enumerate}

\item Additionally, if you are including theoretical proofs...
\begin{enumerate}
  \item Did you state the full set of assumptions of all theoretical results?
    \answerNA{NA}
	\item Did you include complete proofs of all theoretical results?
    \answerNA{NA}
\end{enumerate}

\item Additionally, if you ran machine learning experiments...
\begin{enumerate}
  \item Did you include the code, data, and instructions needed to reproduce the main experimental results (either in the supplemental material or as a URL)?
    \answerYes{Yes, see App.~\ref{app:release}.}
  \item Did you specify all the training details (e.g., data splits, hyperparameters, how they were chosen)?
    \answerYes{Yes, see Sections \ref{sec:data} and \ref{sec:constructs-and-measures} and App. \ref{app:prompt-templates}.}
     \item Did you report error bars (e.g., with respect to the random seed after running experiments multiple times)?
    \answerNA{We did not train models.}
	\item Did you include the total amount of compute and the type of resources used (e.g., type of GPUs, internal cluster, or cloud provider)?
    \answerYes{Yes, see App. \ref{sec:compute-requirements}.}
     \item Do you justify how the proposed evaluation is sufficient and appropriate to the claims made? 
    \answerYes{Yes, see Section \ref{sec:validation}.}
     \item Do you discuss what is ``the cost`` of misclassification and fault (in)tolerance?
    \answerYes{We discussed validation limitations in Section \ref{sec:limitations}.}
  
\end{enumerate}

\item Additionally, if you are using existing assets (e.g., code, data, models) or curating/releasing new assets, \textbf{without compromising anonymity}...
\begin{enumerate}
  \item If your work uses existing assets, did you cite the creators?
    \answerYes{Yes, see Sections \ref{sec:data} and \ref{sec:constructs-and-measures}.}
  \item Did you mention the license of the assets?
    \answerYes{We used Qwen models licensed under Apache License 2.0, \textsc{StorySeeker} (MIT), the \textsc{NarraBERT} model (ODC-By), and the \textsc{SocialStoryFrames} adapters for Llama 3.1 (Llama 3.1 Community License). We used \texttt{GPT-5.5} and AutoIC under their terms of use. We accessed existing public data dumps of Reddit data collected before API policy restrictions in mid 2023.}
  \item Did you include any new assets in the supplemental material or as a URL?
    \answerYes{Yes, see App.~\ref{app:release}.}
  \item Did you discuss whether and how consent was obtained from people whose data you're using/curating?
    \answerYes{Yes, see the ``Ethical Statement'' section.}
  \item Did you discuss whether the data you are using/curating contains personally identifiable information or offensive content?
    \answerYes{Yes, see the ``Ethical Statement'' section.}
\item If you are curating or releasing new datasets, did you discuss how you intend to make your datasets FAIR (see \citet{fair})?
\answerYes{Yes, see App.~\ref{app:release}.}
\item If you are curating or releasing new datasets, did you create a Datasheet for the Dataset (see \citet{gebru2021datasheets})? 
\answerNo{No, although we document the data pipeline in Section~\ref{sec:data} and App.~\ref{app:dataset-details-all}.}
\end{enumerate}

\item Additionally, if you used crowdsourcing or conducted research with human subjects, \textbf{without compromising anonymity}...
\begin{enumerate}
  \item Did you include the full text of instructions given to participants and screenshots?
    \answerNA{NA}
  \item Did you describe any potential participant risks, with mentions of Institutional Review Board (IRB) approvals?
    \answerNA{NA}
  \item Did you include the estimated hourly wage paid to participants and the total amount spent on participant compensation?
    \answerNA{NA}
   \item Did you discuss how data is stored, shared, and deidentified?
   \answerNA{NA}
\end{enumerate}

\end{enumerate}

\appendix
\setcounter{secnumdepth}{2}

\section{Dataset Details}
\label{app:dataset-details-all}
\subsection{Data Pipeline Details}\label{app:data-details}
\subsubsection{Community Selection}\label{app:community-selection}
We select subreddits by balancing topical and normative diversity with sufficient within-community scale for our filtering and matching procedures, which benefit from large candidate pools within each subreddit. We group candidate subreddits by topic using a taxonomy and labels from prior work \citep{Fiesler2018-jr, Lloyd2025-rj}, rank them by size, and review the $50$ largest communities per topic to obtain a broad but manageable candidate set with substantial activity. We annotate each subreddit with metadata, including self-descriptions and \textit{community archetype} labels \cite{Prinster2024-zt}. The first author then qualitatively selects 2--5 subreddits per topic based on community size, topical coverage, and variation in norms and interaction styles.
\subsubsection{Initial Filtering}\label{app:filtering}
We apply keyword filters to remove content marked as removed or edited, and we exclude link-only, image, or video posts. We also remove non-English utterances (detected with \texttt{fast-langdetect}) and utterances longer than $3{,}000$ characters. Finally, we discard comments without a full parent path to the root post because we use conversational context during the feature extraction stage. At the sampling stage, we also require parents to be at least $125$ characters long.
\subsubsection{Intent Filtering}\label{app:intent-filtering}
Using the communicative-intent framework of \citet{Mire2025-wm}, we keep utterances with one or more of the following intents: persuade/debate (\texttt{persuade\_debate}), provide emotional support (\texttt{provide\_emotional\_support}), request emotional support (\texttt{request\_emotional\_support}), provide info support (\texttt{provide\_info\_support}), share experiences (\texttt{provide\_experiential\_accounts}), and self-affirm (\texttt{affirm\_identity\_self}). We drop utterances whose intent falls exclusively into the other subtypes --- request info support, request experiential accounts, and entertainment --- because they lack a clear propositional or perspectival stimulus for readers to respond to, or operate at themes too abstract to concretize for our classification task (e.g., implicit values embedded in entertainment). This step ensures the classification task is well-defined and approachable for annotators.
\subsubsection{Point of View Filtering} 
\label{app:pov-filtering}
We focus on first-person stories, which we presume are the predominant narrative point of view on Reddit. Using a shared definition for human annotators and \texttt{Qwen3.5-9B} (App. \ref{app:prompt-templates-firstPerson}), two authors independently annotated $N=80$ parents where narrativity $\geq 0.5$. Agreement was very high: $\kappa=0.86$. \texttt{Qwen3.5-9B} performance relative to the first author's annotations was also strong, with a micro-F$_1$ of $0.91$ and a macro-F$_1$ of $0.79$. We use the classifier to filter out high-narrativity parents not written in the first-person perspective. For \textsc{StorySeeker}, this removes $3{,}954$ of $27{,}887$ stories (14\%), reducing the unmatched dataset from $98{,}771$ to $94{,}817$ parents; all reported counts are post-filter. Under \textsc{ArgusStory}, \textsc{PersonalStory}, and \textsc{NarraBERT}, it removes $6{,}845$ (20\%), $20{,}976$ (28\%), and $278$ (4\%) stories, respectively.

\begin{table*}[p]
\centering
\small
\begin{tabular}{llrr}
\toprule
Subreddit & Topic & Matched & Unmatched \\
\midrule
\texttt{offmychest} & Support & 2,521 & 4,841 \\
\texttt{doordash} & Food & 2,252 & 3,629 \\
\texttt{relationship\_advice} & Support & 1,508 & 2,932 \\
\texttt{keto} & Food & 1,291 & 2,415 \\
\texttt{vegan} & Support & 1,204 & 3,349 \\
\texttt{AITAH} & Meta & 1,106 & 2,925 \\
\texttt{StardewValley} & Video Games & 1,084 & 2,925 \\
\texttt{Eldenring} & Video Games & 1,007 & 2,995 \\
\texttt{horror} & Entertainment & 916 & 3,783 \\
\texttt{leagueoflegends} & Video Games & 843 & 3,862 \\
\texttt{Baking} & Food & 843 & 2,212 \\
\texttt{Frugal} & Learning & 755 & 2,810 \\
\texttt{cscareerquestions} & Tech/Science & 709 & 2,437 \\
\texttt{unpopularopinion} & Culture & 702 & 4,890 \\
\texttt{ForeverAlone} & Support & 638 & 1,415 \\
\texttt{gardening} & Hobby & 630 & 2,186 \\
\texttt{MakeupAddiction} & Hobby & 615 & 1,392 \\
\texttt{army} & Support & 603 & 2,816 \\
\texttt{tifu} & Meta & 589 & 2,154 \\
\texttt{DIY} & Hobby & 511 & 1,983 \\
\texttt{BravoRealHousewives} & Entertainment & 449 & 1,683 \\
\texttt{running} & Sports & 446 & 946 \\
\texttt{kpopthoughts} & Music & 445 & 2,468 \\
\texttt{CFB} & Sports & 413 & 4,400 \\
\texttt{writing} & Writing & 402 & 2,732 \\
\texttt{techsupport} & Tech/Science & 392 & 854 \\
\texttt{LegalAdviceUK} & Learning & 310 & 1,271 \\
\texttt{wallstreetbets} & Business/Orgs & 309 & 3,584 \\
\texttt{GenX} & Culture & 299 & 1,553 \\
\texttt{ufc} & Sports & 247 & 1,648 \\
\texttt{explainlikeimfive} & Learning & 213 & 3,528 \\
\texttt{Metalcore} & Music & 181 & 1,335 \\
\texttt{Letterboxd} & Entertainment & 173 & 1,399 \\
\texttt{religion} & Learning & 163 & 1,621 \\
\texttt{Millennials} & Culture & 96 & 352 \\
\texttt{financialindependence} & Business/Orgs & 95 & 533 \\
\texttt{changemyview} & Learning & 76 & 1,382 \\
\texttt{barstoolsports} & Entertainment & 76 & 379 \\
\texttt{bodybuilding} & Hobby & 68 & 216 \\
\texttt{popheads} & Music & 66 & 578 \\
\texttt{AskALiberal} & Politics & 51 & 1,229 \\
\texttt{CharacterRant} & Writing & 45 & 940 \\
\texttt{AskConservatives} & Politics & 41 & 1,157 \\
\texttt{indieheads} & Music & 25 & 342 \\
\texttt{IAmA} & Meta & 17 & 122 \\
\texttt{centrist} & Politics & 13 & 361 \\
\texttt{nosleep} & Writing & 13 & 105 \\
\texttt{hardware} & Tech/Science & 7 & 148 \\
\bottomrule
\end{tabular}
\caption{Per-subreddit parent counts in the matched ($N_{\text{matched}}=25{,}458$) and unmatched ($N=94{,}817$) datasets for \textsc{StorySeeker} narrativity.}
\label{tab:dataset_counts_t2}
\end{table*}

\begin{figure*}[t]
    \centering
    \includegraphics[width=0.9\textwidth]{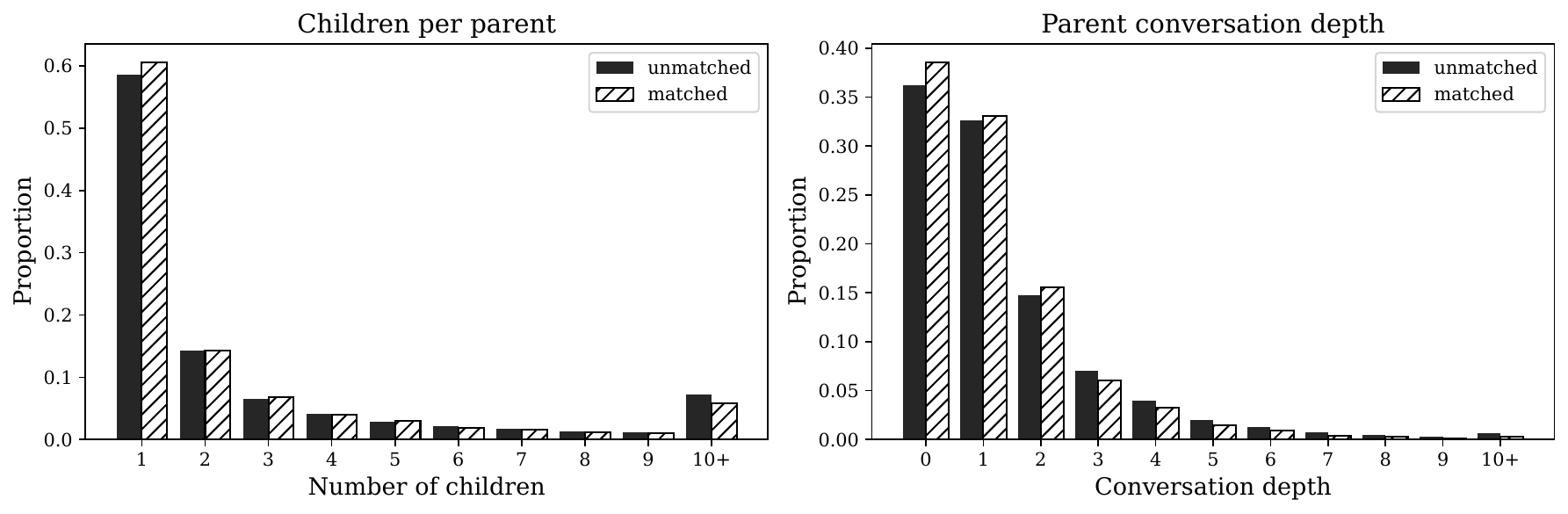}
    \caption{Dataset statistics, including the number of children per parent (left) and parent conversation depth (right).}
    \label{fig:dataset_counts_distribution}
\end{figure*}

\subsection{Dataset Statistics}
\label{app:dataset-statistics}

The complete list of subreddits, along with topic and parent utterance counts for the unmatched and matched datasets, is provided in Table \ref{tab:dataset_counts_t2}. Fig. \ref{fig:dataset_counts_distribution} shows additional statistics, including the number of children per parent and parent conversation depth.

\section{Prompt Templates}
\label{app:prompt-templates}

\subsection{Stance}
\label{app:prompt-templates-stance}

The category-to-score mapping for stance is ``counter'' ($-1$), ``neutral'' ($0$), and ``support'' ($1$).

\begin{tcolorbox}[
  colback=gray!5!white,
  colframe=gray!75!black,
  title=System,
  breakable
]
\small
Your task is to classify the stance that one utterance takes relative to its parent utterance in a conversation. A stance indicates the relationship between the positions, opinions, or claims expressed in the two utterances. \\

There are three possible stance categories:
\begin{itemize}[label={-}, leftmargin=*, nosep]
    \item **support**: The child utterance agrees with, reinforces, or explicitly extends the parent's position, opinion, or claim along the same line of argument. This includes providing additional supporting evidence, elaborating on the same point, or expressing agreement. Note: merely engaging with the topic, answering a question, or adding a separate perspective that doesn't endorse the parent's specific claim does not count as support.
    \item **counter**: The child utterance disagrees with, challenges, or resists the parent's position, opinion, or claim. This includes contradicting, refuting, complicating, or presenting an opposing viewpoint — as well as personal exceptions or qualifications that push against the parent's main claim, even when not framed as explicit disagreement.
    \item **neutral**: Use this category when:
    \begin{enumerate}[label={(\alph*)}, nosep]
        \item The parent utterance doesn't express a clear position, opinion, or claim that could be supported or opposed. This includes questions, requests for help, and factual descriptions without an evaluative stance — when no position is expressed, the child's response is neutral regardless of how substantive or engaged it is, OR
        \item The child utterance doesn't engage with the parent's stance at all (e.g., purely social responses like "thanks" or topic changes), OR
        \item The child utterance acknowledges the parent without taking a clear supportive or opposing stance (e.g., asking clarifying questions, providing tangential information, or making observations that don't clearly align with or against the parent's position). \\
    \end{enumerate}
\end{itemize}

When a child utterance is sarcastic or ironic, classify based on the inferred intent, not the surface sentiment.
\normalsize
\end{tcolorbox}

\begin{tcolorbox}[
  colback=gray!5!white,
  colframe=gray!75!black,
  title=User,
  breakable
]
\small
**Parent Utterance:** \\
{\{parent\_text\}} \\

**Child Utterance:** \\
{\{child\_text\}} \\

**Output instructions:** \\
Classify the child utterance's stance relative to the parent utterance as one of: "support", "counter", or "neutral". \\

Respond in JSON as follows: \\
\{ \\
"stance": Str<"support", "counter", or "neutral"> \\
\}
\normalsize
\end{tcolorbox}

\subsection{Empathy}
\label{app:prompt-templates-empathy}
We prompt the LLM to measure cognitive empathy and affective empathy separately on 3-point scales that range from ``negated'' ($-1$) to ``absent'' ($0$) to ``present'' ($1$). We then sum the scores from the two components for the overall empathy score, which ranges from $-2$ to $2$. Thus, the highest empathy score requires the presence of both cognitive and affective empathy. 

\begin{tcolorbox}[
  colback=gray!5!white,
  colframe=gray!75!black,
  title=System,
  breakable
]
\small
You are an expert annotator rating the empathy a child reply expresses toward the **parent speaker** in a Reddit conversation. \\

\# What empathy is (and is not) \\

Empathy is about how the child relates to the parent's **inner experience** — their feelings, their perspective on their own situation, their emotional state. It is NOT about whether the child agrees or disagrees with the parent's claims or positions (that is stance, a separate dimension). \\

A reply can disagree strongly with the parent [counter-stance] while still acknowledging their experience [empathic]. A reply can agree entirely [supportive-stance] while showing no empathy whatsoever (purely epistemic agreement). Empathy and stance are independent. \\

**Only** empathy directed at the **parent speaker's own experience** counts. Empathy toward third parties the parent mentions does not count. \\

\# Two components \\

Rate each component independently: \\

\#\# 1. Affective empathy (vicarious experience or sympathy) \\
Does the child resonate with or respond to the parent's emotional state? \\
\begin{itemize}[label={-}, leftmargin=*, nosep]
    \item **present**: Any clear signal of emotional resonance or other-oriented concern toward the parent — including:
    \begin{itemize}[label={-}, leftmargin=*, nosep]
        \item Explicit sharing: "I feel that too", "I'm so sorry this happened to you", "that sounds awful"
        \item Implicit/tonal mirroring: matching the emotional register of the parent (e.g., responding to distress with warmth, responding to humor with humor in a way that validates the feeling behind it)
        \item Commiseration: "ugh, that sucks", "I hate when that happens", "we've all been there"
        \item Shared experience: "I went through the exact same thing" (when framed as resonance, not just a topic shift)
        \item Prosocial concern: "hope you feel better", expressions of care or support for the parent's wellbeing
    \end{itemize}
    \item **absent**: No signal of emotional resonance. The reply engages with the topic, argument, or content but treats the parent as an epistemic agent (someone making claims) rather than an experiencing subject (someone feeling something). Advice, correction, counter-argument, or factual elaboration alone = absent. \\
    \item **negated**: The child actively works *against* the parent's emotional experience — minimizing, mocking, dismissing, or invalidating their feelings. Requires an active move, not just absence. Examples: "you're being dramatic/oversensitive", "it's not a big deal", "you shouldn't feel that way", sarcastic mockery of the parent's distress. \\
\end{itemize}

\#\# 2. Cognitive empathy (mentalizing) \\
Does the child show understanding of the parent's perspective, situation, or why they see things as they do? \\
\begin{itemize}[label={-}, leftmargin=*, nosep]
    \item **present**: A signal that the child has genuinely modeled the parent's perspective, situation, or inner experience — going beyond ordinary conversational relevance. Examples:
    \begin{itemize}[label={-}, leftmargin=*, nosep]
        \item Explicit acknowledgment: "I can see where you're coming from", "that makes sense given your situation"
        \item Deep situational modeling: The response reveals the child has understood *why* the parent sees things as they do or what it is like to be in their position — e.g., anticipating an unstated concern, noting something the parent didn't say but that clearly follows from their specific circumstances, or framing a response in a way that could only come from having inhabited the parent's particular viewpoint
        \item Legitimizing the parent's reaction: noting that the parent's response is understandable or reasonable given their situation, even if ultimately disagreeing with the conclusion
        \item Engaging with the parent's framing: taking seriously the specific categories, concerns, or way of seeing that the parent foregrounded, in a way that signals those were understood as meaningful to the parent
    \end{itemize}
    \item **absent**: The response engages the topic or argument without modeling the parent's specific perspective. Generic advice, purely factual responses, and counter-arguments that engage the claim but not the reasoning behind it = absent. Disagreement alone is absent, not negated.
    \item **negated**: The child actively dismisses the *legitimacy* of the parent's perspective or way of seeing things — not just the conclusion, but the right to hold that view or frame. Examples: "that's a ridiculous way to look at it", "no reasonable person would think that", invalidating the parent's framing as irrational or unworthy of engagement. Plain disagreement, correction, or counter-argument = absent, not negated. \\
\end{itemize}

\# The absent/negated boundary (critical) \\
The distinction between absent and negated is whether the response actively *works against* the parent's inner world: \\
- Absent: the inner world is simply not engaged (the child speaks past it) \\
- Negated: the inner world is actively denied, mocked, or delegitimized \\

Counter-argument, blunt opinion, factual correction, terse response, or advice without emotional engagement = **absent** on both components. These never alone justify a negated rating. \\
\normalsize
\end{tcolorbox}

\begin{tcolorbox}[
  colback=gray!5!white,
  colframe=gray!75!black,
  title=User,
  breakable
]
\small
**Parent Utterance:** \\
\{parent\_text\} \\

**Child Utterance:** \\
\{child\_text\} \\

\# Task \\
Rate the affective and cognitive empathy the *child* expresses toward the *parent* speaker. \\

\# Output Instructions \\
Return only a single JSON object with exactly two keys, and no other text:

\{"affective": "<present|absent|negated>", "cognitive": "<present|absent|negated>"\}

\normalsize
\end{tcolorbox}

\subsection{Integrative Complexity}
\label{app:prompt-templates-ic}

\begin{tcolorbox}[
  colback=gray!5!white,
  colframe=gray!75!black,
  title=System,
  breakable
]
\small
You are an expert annotator trained in psycholinguistics, tasked with rating the *integrative complexity* expressed in Reddit comments. Specifically, given a parent utterance and its child reply utterance from a Reddit conversation, you will rate the *child utterance* on a 7-point Likert scale following the coding manual below. \\

\# Coding Manual \\
*Integrative complexity* is defined in terms of two cognitive structural variables: \\
- *differentiation*: perception of multiple perspectives or dimensions when considering something \\
- *integration*: building conceptual connections among differentiated perspectives and/or dimensions \\

**Note on length and quantity of points:** Length and number of points do not in themselves indicate higher IC. Multiple examples or arguments that all serve the same perspective — without differentiating between viewpoints or drawing out tensions and relationships among aspects of an issue — do not increase IC. Ask whether additional points introduce genuine differentiation (new perspectives or dimensions recognized) or integration (dynamic relationships drawn out), or whether they simply accumulate support for a single view. \\

Rating guidelines: \\

\#\# 1 \\
No sign of either conceptual differentiation or integration. Reliance on simple, one-dimensional rules when interpreting events and responding to opinions. Ignores or rejects alternative perspectives. IC=1 is also the fallback for any response that simply lacks differentiation or integration, even without overt closed-mindedness or absolutism. \\

\#\#\# Critical Indicators \\
1. only one perspective considered legitimate \\
2. reliance on absolute or dichotomous categorical rules with no room for ambiguity or uncertainty \\

\#\#\# Specific Indicators \\
1. *Compartmentalization* - rigid, all-or-none thinking \\
2. *Dominance of a Single Evaluative Rule*: lumping multiple things together and subordinating them to one overall evaluative rule \\
3. *Conflict Avoidance*: compartmentalization, isolation of alternatives, and discounting of alternatives to avoid ambiguity, complexity, and conflict \\
4. *Prescriptive Generalizations*: offers far-reaching advice on how people should think, feel, or act, with no qualifications or awareness of contextual limitations \\
5. *Temporal Sequencing or Exposition*: dry temporal sequencing or descriptive exposition without differentiation or integration \\

\#\# 2 \\
Recognizes the potential for looking at the same issue in different ways or along different dimensions. Differentiations, however, are not fully developed. \\

\#\#\# Critical Indicators \\
Awareness of the potential or conditional acceptance of different perspectives or dimensions, even if not explicitly stated or named. Simple qualification, without elaboration. \\

\#\#\# Specific Indicators \\
1. *Conditional acceptance of other perspectives or dimensions*: indicates that an attitude need not be all-or-none, but rather a matter of degree that hinges on a particular condition. \\
2. *Conditional statements*: open-ended, rather than absolute, conditions for accepting an attitude/position. \\
3. *Conditions for a hypothetical outcome*: considers hypothetical or counterfactual outcomes \\
4. *Exception to the rule*: qualifies a generalization or stated perspective \\
5. *Emerging recognition of alternate perspectives or dimensions*: mentions that others may hold different perspectives (without elaborating); includes implicit forms such as conceding a point (which implicitly holds a prior contrasting perspective alongside the acknowledged one) or presenting a contrasting experience with openness rather than dismissal \\
6. *Increased tolerance for ambiguity*: expresses comfort with or tolerance for a degree of open-mindedness or uncertainty \\

\#\# 3 \\
Clearly describes at least two different ways of interpreting the same information and recognizes that both can exist at the same time. May explain when each perspective applies, but no evidence of conceptual integration. \\

\#\#\# Critical Indicators \\
Recognition of alternative perspectives or different dimensions, and the acceptance of these as being relevant, legitimate, justifiable, valid, etc. \\

\#\#\# Specific Indicators \\
1. *Multiple perspectives*: recognizes that others can or do disagree and does not disparage them on that basis; presenting a contrasting experience as genuinely compatible with the parent's (rather than as a correction) qualifies \\
2. *Multiple dimensions*: recognizes more than one aspect of an event, situation, issue, person, or object \\
3. *Alternatives and conditions for application*: complex conditional reasoning, i.e. specifying conditions when different outcomes/perspectives are more acceptable/likely \\
4. *Probability statements*: specifies independent causes or determinants of the likelihood of some event \\
5. *Temporal perspectives*: demonstrates understanding that perspectives are temporally-grounded, and are sensitive to the impact of experiences over time \\
6. *Increased tolerance for ambiguity*: considers a number of parallel or contradictory perspectives without resorting to absolutism or straw man arguments \\

\#\# 4 \\
\#\#\# General Explanation \\
Earlier levels focused on the presence or absence of differentiation. Beginning at Level 4, integration is also required. A rating of 4 requires two features: (a) clear representation of alternative perspectives or dimensions, and (b) implicit recognition that these alternatives may be dynamically related. \\

\#\#\# Critical Indicators \\
Acknowledges multiple perspectives and suggests they may interact or influence one another. \\

\#\#\# Specific Indicators \\
1. *Withholding judgment*: notes that further info is needed before making strong statements about the relationship between various alternatives \\
2. *Tension between alternatives*: presents alternatives in such a way that suggests tension between or among them \\
3. *Integration expressed probabilistically*: uses probability or uncertainty language to suggest possible relationships among perspectives. \\
4. *Integration expressed as a superordinate statement*: makes an overarching statement that captures a tension or contradiction, which is then elaborated through multiple perspectives or dimensions. \\

\#\# 5 \\
\#\#\# General Explanation \\
Explicit integration of alternative perspectives, including mutual influence, negotiation, causal relationships, or synthesis. \\

\#\#\# Critical Indicators \\
Multiple perspectives are held simultaneously and treated as interactive. The author recognizes their partial legitimacy and combines them to produce an outcome none could generate alone. \\

\#\#\# Specific Indicators \\
1. *Mutual influence and interdependence*: recognizes two or more alternatives as being in a mutually dynamic relationship \\
2. *Negotiation*: trade-off reasoning when it is recognized that two alternative perspectives or goals cannot be simultaneously held or pursued fully \\
3. *Causal attributions*: attempts to explain why people may hold different views, often using a unifying or higher-order concept linking them. \\
4. *Synthesis*: expresses a novel insight related to multiple alternatives \\

\#\# 6 \\
High-level interaction where the author works with multiple schemata. Alternatives are dynamic plans or processes with multiple interacting parts. These alternatives are compared, contrasted, or integrated to produce outcomes. Global organizing principles (e.g., temporal, causal, ideological) may guide the analysis. \\

\#\#\# Critical Indicators \\
The combination of (a) a global overview and (b) indication of the dynamic interaction between alternatives. At least one of (a) or (b) should be explicit. \\

\#\#\# Specific Indicators \\
1. *Comparison of outcomes*: awareness of two alternative courses of action and a comparison of their long-term implications. \\
2. *Systemic analysis*: describes how an existing relationship, network, or system is affected by or adapts to changes in internal or external variables \\
3. *Hypothesis testing*: defines two alternatives or systems and then reasons about how the hypothetical systems would respond to new information or changes over time. \\

\#\# 7 \\
An overarching perspective explains the nature (not merely the existence) of the relationship between alternatives, not just their existence. Alternatives are clearly delineated, and the explanation shows how they fit within a broader organizing view. \\

\#\#\# Critical Indicators \\
1. Presents an overarching viewpoint explaining the organizing principles (e.g., temporal, causal, theoretical) of the concept or issue at hand \\
2. Explains how different levels of the system interact, demonstrating the validity of the overarching perspective. Shows specific, dynamic relationships where each level influences the others. \\

\#\#\# Specific Indicators \\
1. *Hierarchical integration*: multiple organizing principles are integrated and synthesized into a broader framework. \\
2. *Comparison of outcomes*: the aspects of the issue at hand are examined from a global perspective and connected to an organizing principle while detailing the dynamics of at least one aspect. \\
3. *Systemic analysis*: specific complex interactions within a system are analyzed using a unifying overarching perspective \\
4. *Complex trade-offs among conflicting goals*: takes a step back to engage in a thorough evidence-based comparative analysis of several conflicting perspectives, dimensions, or strategies. \\
\normalsize
\end{tcolorbox}

\begin{tcolorbox}[
  colback=gray!5!white,
  colframe=gray!75!black,
  title=User,
  breakable
]
\small
**Parent Utterance:** \\
\{parent\_text\} \\

**Child Utterance:** \\
\{child\_text\} \\

\# Task \\
Rate the integrative complexity of the *child utterance*. \\

\# Output Instructions \\
Return only a single integer between one and seven, enclosed in square brackets. Do not include any other text, words, explanations, punctuation, or formatting. The entire response must consist solely of the bracketed number (e.g., [RATING]).
\normalsize
\end{tcolorbox}

\subsection{Emotional Intensity}
\begin{tcolorbox}[
  colback=gray!5!white,
  colframe=gray!75!black,
  title=System,
  breakable
]
\small
You are an expert annotator rating the *emotional intensity* of a Reddit post. \\

\# Definition \\
Emotional intensity refers to the degree to which **language** expresses or conveys strong feelings, affect, or emotional engagement. Rate the linguistic expression — not the emotional significance of the topic or situation. A post discussing a painful breakup in calm, analytical language scores low; a post discussing pizza with vivid enthusiasm and exclamation points scores higher. \\

\# Default Starting Point \\
**Begin at 0 (Neutral) and move up or down only when you see clear positive evidence.** Moving to -1 requires evidence of deliberate detachment, restraint, or clinical flatness. Moving to 1 or 2 requires evidence of expressive emotional language. If the text is conversational but you cannot point to specific markers that push it clearly toward either pole, stay at 0. \\

\# Scale \\
Rate the emotional intensity of the utterance on a 4-point scale: \\
-1. "Detached": Impersonal, clinical, dry, or strictly matter-of-fact tone. No affective words, no evaluative language with personal stake, no expressive punctuation. May range from mechanical/technical description to simply restrained and flat. May acknowledge facts about emotions without expressing them. *Casual or informal language alone does not qualify — detachment requires active evidence of flatness or restraint.* E.g. "My family doesn't ask how I'm doing." \\
0. "Neutral" *(default)*: Conversational, informal, or mildly opinionated language without clear emotional charge in either direction. The text may have a light personal voice or mild evaluative words but no strong affective expression. Also use 0 when the text is too short or ambiguous to judge. E.g. "I've been thinking about this and I'm not sure what the right call is." \\
1. "Somewhat Emotional": Clearly expressive language that conveys feeling and engages readers emotionally. Requires at least one identifiable emotional marker: vivid or affectively loaded adjectives, personal emotional reactions, exclamation point(s), intensifiers ("really," "so," "absolutely"), or evaluative language with evident personal stake. E.g. "I'm really worried about this - it's frustrating that we haven't found a solution yet!" \\
2. "Very Emotional": Raw, vivid, and intense emotional expression with powerful language aimed at making readers feel strongly. Multiple markers working together: intensifiers, metaphor, emotive punctuation (!!!, caps), strong affective words, hyperbole. A single emotional word or mild enthusiasm does not reach 2. \\

\# Emotional Markers (non-exhaustive) \\
\begin{itemize}[label={-}, leftmargin=*, nosep]
    \item **Lexical**: emotionally loaded adjectives/adverbs ("miserable," "thrilled," "furious"), strong evaluative words ("toxic," "monster," "incredible"), intensifiers before emotional terms
    \item **Syntactic**: exclamations, rhetorical questions used for effect, dramatic parentheticals
    \item **Orthographic**: \texttt{!!}, \texttt{!?}, ALL CAPS for emphasis, ellipses for dramatic trailing off 
    \item **Structural**: suspense or deliberate build-up toward a reveal, dramatic sequencing, short staccato sentences used for impact 
    \item **Repetition**: repeated words or phrases for emphasis ("Everything. Everything was gone."), anaphora
    \item **Discursive**: direct address pulling the reader in ("you have to understand...", "imagine if..."), confession or vulnerability framing ("I can't believe I'm even posting this")
\end{itemize}
\normalsize
\end{tcolorbox}

\begin{tcolorbox}[
  colback=gray!5!white,
  colframe=gray!75!black,
  title=User,
  breakable
]
\small
**Utterance:** \\
{\{parent\_text\}} \\

\# Task \\
Rate the emotional intensity of the utterance above. \\

\# Output Instructions \\
Return only a single integer from the set \{-1, 0, 1, 2\}, enclosed in square brackets. Do not include any other text, words, explanations, punctuation, or formatting. The entire response must consist solely of the bracketed number (e.g., [RATING]).

\normalsize
\end{tcolorbox}

\subsection{Subjectivity}
\begin{tcolorbox}[
  colback=gray!5!white,
  colframe=gray!75!black,
  title=System,
  breakable
]
\small
You are an expert annotator rating the *subjectivity* of a Reddit post. \\

\# Definition \\
Subjectivity refers to the degree to which language reflects personal perspective, interpretation, opinion, or inner experience, as opposed to presenting verifiable, objective facts. \\

\# Default Starting Point \\
**Begin at 0 (Neutral) and move up or down only when you see clear positive evidence.** Moving to -1 requires evidence of objective, factual, or externalized language with minimal personal perspective. Moving to 1 or 2 requires evidence of personal opinion, interpretation, or inner experience. \\

\# Scale \\
Rate the subjectivity of the utterance on a 4-point scale: \\
-1. "Objective": Factual or primarily factual with minimal subjective elements. Presents data, observations, or information with little or no personal opinion or interpretation. Uses neutral or descriptive language, limited evaluative terms or personal judgments. May include widely-accepted interpretations presented as fact. E.g. "North Carolina has mountains and coastline." \\
0. "Neutral" *(default)*: Balanced mix of objective facts and subjective elements, or neither. May combine verifiable information with personal perspectives, uses both descriptive and evaluative language. Also includes first-person event reporting without interpretation ("I had an order and realized the other dasher grabbed it") and evaluative claims stated without personal grounding ("X is wrong", "this never works"). \\
1. "Somewhat Subjective": Reflects personal perspective, interpretation, and experience. Emphasizes opinions, feelings, and perceptions while potentially referencing some factual basis or events. Opinions should be anchored to the speaker's vantage point ("to me", "personally", "from my experience", "I would think") — impersonal evaluation stays at 0. E.g. "To me it felt like..." \\
2. "Very Subjective": Strongly perception-based and centered on personal feelings, beliefs, or interpretations. Strong emphasis on a person's particular phenomenological vantage point. Less concern with describing 'objective' aspects of a situation or justifying feelings/perceptions. E.g. "I don't even know how to describe it, it hit me in a way I wasn't expecting and I'm still sitting with it."
\normalsize
\end{tcolorbox}

\begin{tcolorbox}[
  colback=gray!5!white,
  colframe=gray!75!black,
  title=User,
  breakable
]
\small
**Utterance:** \\
\{parent\_text\} \\

\# Task \\
Rate the subjectivity of the utterance above. \\

\# Output Instructions \\
Return only a single integer from the set {{\{-1, 0, 1, 2\}}}, enclosed in square brackets. Do not include any other text, words, explanations, punctuation, or formatting. The entire response must consist solely of the bracketed number (e.g., [RATING]).
\normalsize
\end{tcolorbox}

\subsection{First-Person Point of View (Narratives)}
\label{app:prompt-templates-firstPerson}
\begin{tcolorbox}[
  colback=gray!5!white,
  colframe=gray!75!black,
  title=System,
  breakable
]
\small
You are a text classification assistant. \\

The text you will receive has been identified as containing at least one story span (a sequence of related events involving at least one character). Your task is to classify whether that story is told from a first-person perspective. \\

A story is first-person if it is a first-hand experience and the main protagonist is an individual --- specifically the writer themselves. Note that the narrator counts as a character and can serve as the protagonist. Stories told from a second- or third-person perspective are not first-person.
\normalsize
\end{tcolorbox}

\begin{tcolorbox}[
  colback=gray!5!white,
  colframe=gray!75!black,
  title=User,
  breakable
]
\small
**Utterance:** \\
\{text\} \\

\# Task \\
Classify whether the story in this utterance is told from a first-person perspective. \\

\# Output Instructions \\
Return only [True] if the story is first-person, or [False] if it is not. Do not include any other text, words, explanations, punctuation, or formatting.
\normalsize
\end{tcolorbox}

\subsection{Event Centricity}
\label{app:prompt-templates-eventCentricity}
\begin{tcolorbox}[
  colback=gray!5!white,
  colframe=gray!75!black,
  title=System,
  breakable
]
\small
You are an expert annotator rating the *event centricity* of a Reddit post. \\

\# Definitions \\
**Event:** a specific occurrence that actually happened at a particular time, for which one can identify what happened and who or what it happened to. Events can happen to anyone, including third parties, and can be verbs ("she slammed the door") or nouns ("after the crash"). Present-tense retelling of a specific episode also counts ("so I walk in and he starts yelling"). \\ Events include: \\
- Actions and incidents ("I stepped on a needle", "they cancelled my order"). \\
- Communication at a specific time ("he said he was leaving", "I told her no", "I called support"). \\
- Noticing, realizing, or changing state at a specific time ("I saw the save file", "I realized he was lying", "I got sick"). \\

**Not events** (a text made only of these is rated 1, however many actions it mentions): \\
- Habits, ongoing activities, and states ("I go to the gym every morning", "I'm studying for finals", "I'm anxious"). \\
- Hypothetical, conditional, or future situations ("if they're strong, back up", "I'm going to tell him"). \\
- Instructions, tips, and advice, even when they list steps ("take the GPU out, then test the RAM"). \\
- Generic or rhetorical descriptions of what "you" or people do. \\
- Negated actions, unless something specifically failed to happen at a particular time ("the door wouldn't open"). \\

**Related events:** two events are related if one plausibly causes or enables the other: \\
- Direct cause: event 1 is sufficient to produce event 2. \\
- Enablement: event 1 opens conditions for event 2 without being sufficient. \\

\# Scale \\
Rate the event centricity of the utterance on a 5-point scale: \\
1. No events. \\
2. One event or multiple unrelated events. \\
3. Two related events. \\
4. Three or more related events, but much of the text (e.g., half or more) is not focused on a sequence of events. \\
5. Three or more related events, and the sequence of events structures most of the text. \\

\# Notes \\
- Relatedness only requires a plausible link, not an explicitly stated one; events in the same episode are usually related. A list of separate activities (e.g., movies watched this week) is unrelated unless one leads to another. \\
- If only some events are related, count only the related ones. For example, five events where only two are related is rated 3. \\
- A text can recount several episodes; each episode's chain of related events counts toward the rating. \\
- Framing does not count against a 5: background that sets up the episode (who is involved, what usually happens), and a short closing reaction, question, or TL;DR ("AITA?", "What should I do?"). Rate 5 when the chain of events is the body of the text. \\
\normalsize
\end{tcolorbox}

\begin{tcolorbox}[
  colback=gray!5!white,
  colframe=gray!75!black,
  title=User,
  breakable
]
\small
**Utterance:** \\
\{parent\_text\} \\

\# Task \\
Rate the event centricity of the utterance above. \\

\# Output Instructions \\
Return only a single integer from the set \{1, 2, 3, 4, 5\}, enclosed in square brackets. Do not include any other text, words, explanations, punctuation, or formatting. The entire response must consist solely of the bracketed number (e.g., [RATING]). \\
\normalsize
\end{tcolorbox}

\section{Metric Validation}

\subsection{IAA}
\label{app:iaa}

\begin{table}[h]
\centering
\small
\begin{tabular}{lrrr}
\toprule
& $\kappa$ & $\rho$ & $\tau$ \\
\midrule
\multicolumn{4}{l}{\textit{Child-level}} \\
\enspace Stance & 0.59 & 0.60 & 0.57 \\
\enspace Empathy & 0.58 & 0.51 & 0.48 \\
\enspace IC & 0.61 & 0.72 & 0.65 \\
\multicolumn{4}{l}{\textit{Parent-level}} \\
\enspace Emo. Intensity & 0.55 & 0.54 & 0.53 \\
\enspace Subjectivity & 0.67 & 0.67 & 0.64 \\
\bottomrule
\end{tabular}
\caption{Inter-annotator agreement between human annotators on $N=90$ pairs for ordinal stance, empathy, integrative complexity (IC), emotional intensity, and subjectivity. We report Cohen's $\kappa$ (quadratic-weighted), Spearman's $\rho$, and Kendall's $\tau$. Macro F1 for stance is 0.71.}
\label{tab:metric_validation_iaa}
\end{table}

Table \ref{tab:metric_validation_iaa} reports the inter-annotator agreement between two human annotators for the LLM-based parent and child measures defined in Sec. \ref{sec:constructs-and-measures}. 

\subsection{GPT Comparison}
\label{app:gpt_comparison}
\begin{table}[h]
\centering
\small
\begin{tabular}{lrrrrr}
\toprule
& $\kappa$ & $\rho$ & $\tau$ & MAE & RMSE \\
\midrule
\multicolumn{6}{l}{\textit{Child-level}} \\
\enspace Stance & 0.77 & 0.77 & 0.74 & 0.26 & 0.57 \\
\enspace Empathy & 0.56 & 0.49 & 0.46 & 0.42 & 0.69 \\
\enspace IC & 0.60 & 0.68 & 0.61 & 0.56 & 1.03 \\
\multicolumn{6}{l}{\textit{Parent-level}} \\
\enspace Emo. Intensity & 0.66 & 0.65 & 0.62 & 0.34 & 0.58 \\
\enspace Subjectivity & 0.78 & 0.78 & 0.74 & 0.24 & 0.51 \\
\bottomrule
\end{tabular}
\caption{Performance of \texttt{GPT-5.5} relative to $N=100$ human annotations for ordinal stance, empathy, integrative complexity (IC), emotional intensity, and subjectivity. We report Cohen's $\kappa$ (quadratic-weighted), Spearman's $\rho$, Kendall's $\tau$, MAE, and RMSE. Macro F1 for stance is 0.76.}
\label{tab:metric_validation_gpt}
\end{table}

To situate the performance of \texttt{Qwen3.5-9B} relative to leading proprietary models, we compare \texttt{GPT-5.5} to the reference human annotations (Table~\ref{tab:metric_validation_gpt}). \texttt{GPT-5.5}'s agreement with the human annotations is moderate to substantial ($0.56$--$0.78$). These results are generally comparable to  \texttt{Qwen3.5-9B}'s performance (see Sec. \ref{sec:validation}), aside from notably stronger stance performance from \texttt{GPT-5.5} (0.08 difference) and stronger \texttt{Qwen3.5-9B} performance for emotional intensity (0.06 difference). Because the prompt was refined during development rounds with \texttt{Qwen3.5-9B}, it may address boundary cases unique to \texttt{Qwen3.5-9B}, which helps explain the roughly equivalent performance between the two models.

\subsection{AutoIC Comparison}
\label{app:autoic}

\begin{table}[h]
\centering
\small
\begin{tabular}{lrrrrr}
\toprule
& $\kappa$ & $\rho$ & $\tau$ & MAE & RMSE \\
\midrule
\enspace AutoIC & 0.58 & 0.54 & 0.49 & 0.63 & 0.95 \\
\bottomrule
\end{tabular}
\caption{Performance of AutoIC relative to $N=100$ human annotations for integrative complexity (IC). We report Cohen's $\kappa$ (quadratic-weighted), Spearman's $\rho$, Kendall's $\tau$, MAE, and RMSE.}
\label{tab:autoic_validation}
\end{table}

For integrative complexity, we additionally evaluate AutoIC \cite{Conway2014-ep, Houck2014-mp, Conway2020-fu}, an existing automatic method for characterizing integrative complexity, against the human annotations as a secondary validation check (Table \ref{tab:autoic_validation}). Agreement is moderate ($\kappa=0.58$), comparable to our LLM-based measure ($\kappa=0.60$) defined in Sec. \ref{sec:constructs-and-measures}. We opt to use the LLM-based method because its predictions for child IC are conditioned on the parent text, whereas AutoIC measurements are not.

\begin{figure*}[t]
    \centering
    \includegraphics[width=\textwidth]{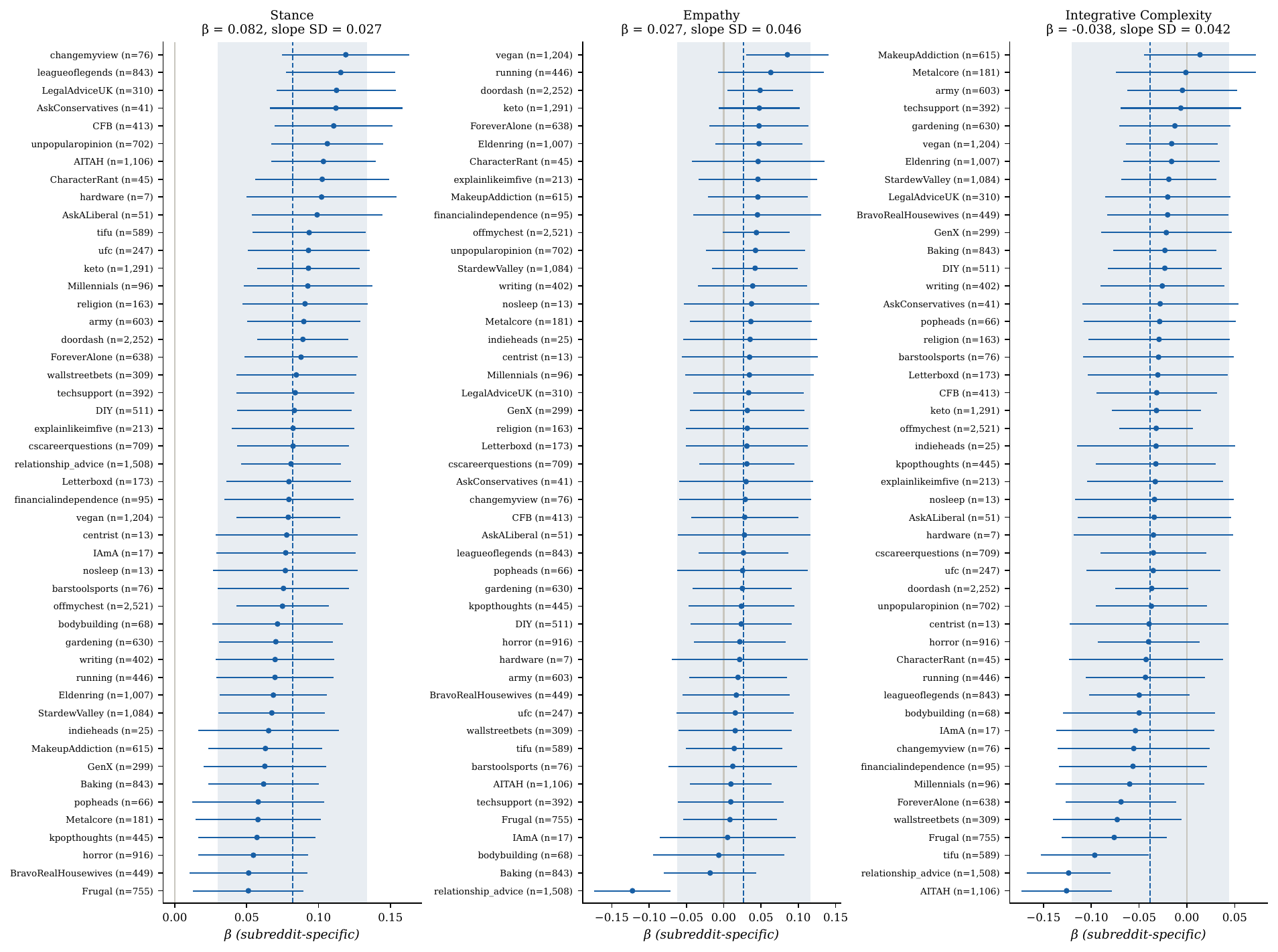}
    \caption{Subreddit-specific narrativity coefficients (\textsc{StorySeeker}, content matching), partially pooled toward the average, with approximate 95\% CIs and the number of matched parents. Dashed line and band: average coefficient $\pm 1.96$ slope SD.}
    \label{fig:subreddit_effects}
\end{figure*}

\section{Additional Results}
\label{app:additional-results}
Fig.~\ref{fig:subreddit_effects} reports the subreddit-specific narrativity coefficients for each outcome in the content-matched model.

\section{Robustness Checks}
\begin{table*}[t]
\centering
\small
\begin{tabular}{llrccc}
\toprule
Narrativity Measure & Match Threshold & Num Pairs & Stance & Empathy & IC \\
\midrule
\multirow{4}{*}{\textsc{StorySeeker}} & \cellcolor{gray!20}$\geq 0.60$ (ref.) & \cellcolor{gray!20}12,729 & \cellcolor{gray!20}$0.08^{***}$ & \cellcolor{gray!20}$0.03^{*}$ & \cellcolor{gray!20}$-0.04^{***}$ \\
 & $\geq 0.55$ & 18,292 & \cellcolor{green!35}$0.08^{***}$ & \cellcolor{green!35}$0.03^{**}$ & \cellcolor{green!35}$-0.04^{***}$ \\
 & $\geq 0.65$ & 6,845 & \cellcolor{green!35}$0.08^{***}$ & \cellcolor{green!12}$0.01^{}$ & \cellcolor{green!35}$-0.04^{**}$ \\
 & $\geq 0.70$ & 2,609 & \cellcolor{green!35}$0.07^{***}$ & \cellcolor{green!12}$0.01^{}$ & \cellcolor{green!35}$-0.03^{*}$ \\
\midrule
\multirow{4}{*}{\textsc{ArgusStory}} & \cellcolor{gray!20}$\geq 0.60$ (ref.) & \cellcolor{gray!20}12,963 & \cellcolor{gray!20}$0.12^{***}$ & \cellcolor{gray!20}$0.08^{***}$ & \cellcolor{gray!20}$-0.06^{***}$ \\
 & $\geq 0.55$ & 19,153 & \cellcolor{green!35}$0.11^{***}$ & \cellcolor{green!35}$0.08^{***}$ & \cellcolor{green!35}$-0.06^{***}$ \\
 & $\geq 0.65$ & 6,771 & \cellcolor{green!35}$0.11^{***}$ & \cellcolor{green!35}$0.07^{***}$ & \cellcolor{green!35}$-0.08^{***}$ \\
 & $\geq 0.70$ & 2,551 & \cellcolor{green!35}$0.13^{***}$ & \cellcolor{green!35}$0.06^{*}$ & \cellcolor{green!35}$-0.08^{***}$ \\
\midrule
\multirow{4}{*}{\textsc{PersonalStory}} & \cellcolor{gray!20}$\geq 0.60$ (ref.) & \cellcolor{gray!20}7,726 & \cellcolor{gray!20}$0.12^{***}$ & \cellcolor{gray!20}$0.07^{***}$ & \cellcolor{gray!20}$-0.02^{}$ \\
 & $\geq 0.55$ & 12,856 & \cellcolor{green!35}$0.13^{***}$ & \cellcolor{green!35}$0.08^{***}$ & \cellcolor{green!12}$-0.03^{**}$ \\
 & $\geq 0.65$ & 3,497 & \cellcolor{green!35}$0.11^{***}$ & \cellcolor{green!35}$0.07^{***}$ & \cellcolor{green!35}$-0.01^{}$ \\
 & $\geq 0.70$ & 1,111 & \cellcolor{green!35}$0.09^{***}$ & \cellcolor{green!12}$0.04^{}$ & $0.00^{}$ \\
\midrule
\multirow{4}{*}{\textsc{NarraBERT}} & \cellcolor{gray!20}$\geq 0.60$ (ref.) & \cellcolor{gray!20}5,085 & \cellcolor{gray!20}$0.07^{***}$ & \cellcolor{gray!20}$0.02^{}$ & \cellcolor{gray!20}$-0.07^{***}$ \\
 & $\geq 0.55$ & 6,843 & \cellcolor{green!35}$0.06^{***}$ & \cellcolor{green!35}$0.02^{}$ & \cellcolor{green!35}$-0.08^{***}$ \\
 & $\geq 0.65$ & 2,833 & \cellcolor{green!35}$0.05^{**}$ & \cellcolor{green!35}$0.04^{}$ & \cellcolor{green!35}$-0.07^{***}$ \\
 & $\geq 0.70$ & 1,137 & \cellcolor{green!12}$0.03^{}$ & $-0.01^{}$ & \cellcolor{green!12}$-0.02^{}$ \\
\bottomrule
\end{tabular}
\caption{Coefficients ($\beta$) for each narrativity measure across cosine similarity thresholds in the content-matched model. $^{*}p<.05$, $^{**}p<.01$, $^{***}p<.001$. Shading denotes agreement with the reference threshold, $\geq$0.60 (gray), within the same narrativity definition. Light green indicates directional (i.e., sign) agreement with reference despite divergence in statistical significance. Dark green indicates that the coefficient matches the reference in both sign and significance.}
\label{tab:sensitivity-cosine}
\end{table*}

\begin{table*}[t]
\centering
\small
\begin{tabular}{llrccc}
\toprule
Narrativity Measure & Specification & Num Pairs & Stance & Empathy & IC \\
\midrule
\multirow{2}{*}{\textsc{StorySeeker}} & \cellcolor{gray!20}Content matching (ref.) & \cellcolor{gray!20}12,729 & \cellcolor{gray!20}$0.08^{***}$ & \cellcolor{gray!20}$0.03^{*}$ & \cellcolor{gray!20}$-0.04^{***}$ \\
 & Within-pair differences & 10,120 & \cellcolor{green!35}$0.08^{***}$ & \cellcolor{green!35}$0.03^{*}$ & \cellcolor{green!35}$-0.02^{*}$ \\
\midrule
\multirow{2}{*}{\textsc{ArgusStory}} & \cellcolor{gray!20}Content matching (ref.) & \cellcolor{gray!20}12,963 & \cellcolor{gray!20}$0.12^{***}$ & \cellcolor{gray!20}$0.08^{***}$ & \cellcolor{gray!20}$-0.06^{***}$ \\
 & Within-pair differences & 10,287 & \cellcolor{green!35}$0.10^{***}$ & \cellcolor{green!35}$0.07^{***}$ & \cellcolor{green!35}$-0.04^{*}$ \\
\midrule
\multirow{2}{*}{\textsc{PersonalStory}} & \cellcolor{gray!20}Content matching (ref.) & \cellcolor{gray!20}7,726 & \cellcolor{gray!20}$0.12^{***}$ & \cellcolor{gray!20}$0.07^{***}$ & \cellcolor{gray!20}$-0.02^{}$ \\
 & Within-pair differences & 5,701 & \cellcolor{green!35}$0.10^{***}$ & \cellcolor{green!35}$0.06^{***}$ & \cellcolor{green!35}$-0.01^{}$ \\
\midrule
\multirow{2}{*}{\textsc{NarraBERT}} & \cellcolor{gray!20}Content matching (ref.) & \cellcolor{gray!20}5,085 & \cellcolor{gray!20}$0.07^{***}$ & \cellcolor{gray!20}$0.02^{}$ & \cellcolor{gray!20}$-0.07^{***}$ \\
 & Within-pair differences & 3,868 & \cellcolor{green!35}$0.06^{**}$ & \cellcolor{green!35}$0.03^{}$ & \cellcolor{green!12}$-0.03^{}$ \\
\bottomrule
\end{tabular}
\caption{Coefficients ($\beta$) for each narrativity measure in the content-matched model (ref., gray) and using only within-pair differences, at cosine similarity $\geq 0.60$. $^{*}p<.05$, $^{**}p<.01$, $^{***}p<.001$. Shading denotes agreement with the reference row of the same narrativity measure. Light green indicates directional (i.e., sign) agreement with reference despite divergence in statistical significance. Dark green indicates that the coefficient matches the reference in both sign and significance.}
\label{tab:robustness-pair-fe}
\end{table*}

\subsection{Alternative Narrativity Measures}
\label{app:alt-narr-measures}
As a sensitivity check, we conduct our main analyses using alternative narrativity measures: \citet{Sara2026-mx}'s \textsc{ArgusStory} model, the Perspective API's \textsc{PersonalStory} attribute \cite{perspective-api}, and a composite measure adapted from \textsc{NarraBERT} \cite{Johnson2026-zj}.  Because each measure removes its own non-first-person stories, the unmatched datasets differ in size: $91{,}926$ (\textsc{ArgusStory}), $77{,}795$ (\textsc{PersonalStory}), and $98{,}459$ (\textsc{NarraBERT}) parents.

\textsc{ArgusStory} adopts the same \textsc{StorySeeker} definition of story but produces a story probability, trained on annotations from seven human raters. Because it is trained solely on posts from the \texttt{r/changemyview} subreddit, its generalizability to other subreddits may be limited. 

\begin{figure}[h]
    \centering
    \includegraphics[width=0.9\columnwidth]{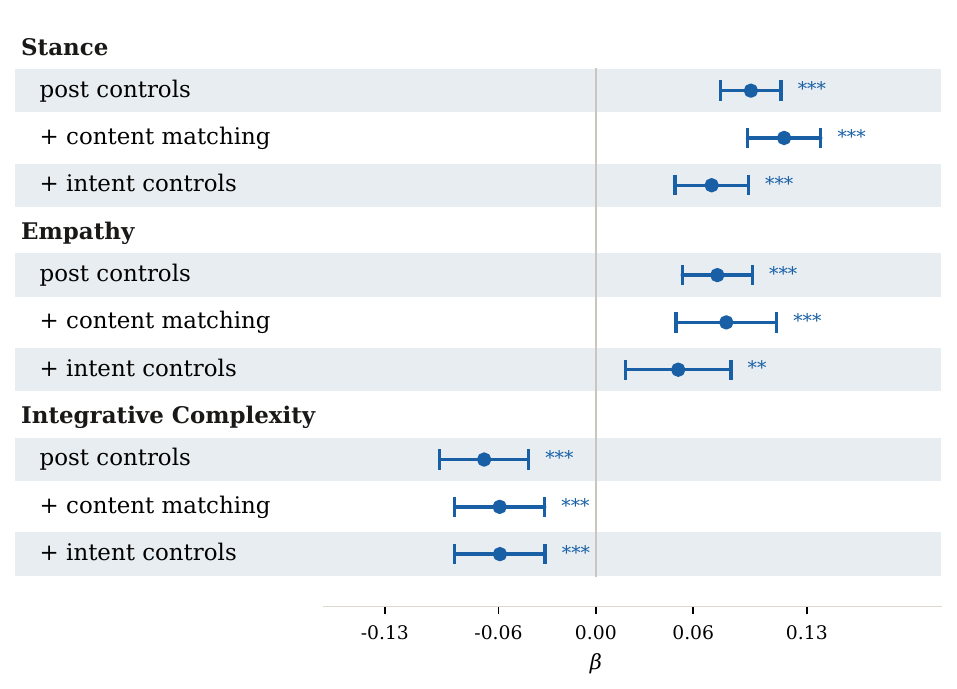}
    \caption{Associations of parent narrativity, measured via \textsc{ArgusStory} \cite{Sara2026-mx}, with mean child stance, empathy, and integrative complexity, under varying levels of controls for text length, content, and intent.}
    \label{fig:argus_main_results_grouped}
\end{figure}

The Perspective API defines a personal-storytelling comment as one that includes ``a personal experience or story as a source of support for the statements made in the comment.''

\begin{figure}[h]
    \centering
    \includegraphics[width=0.9\columnwidth]{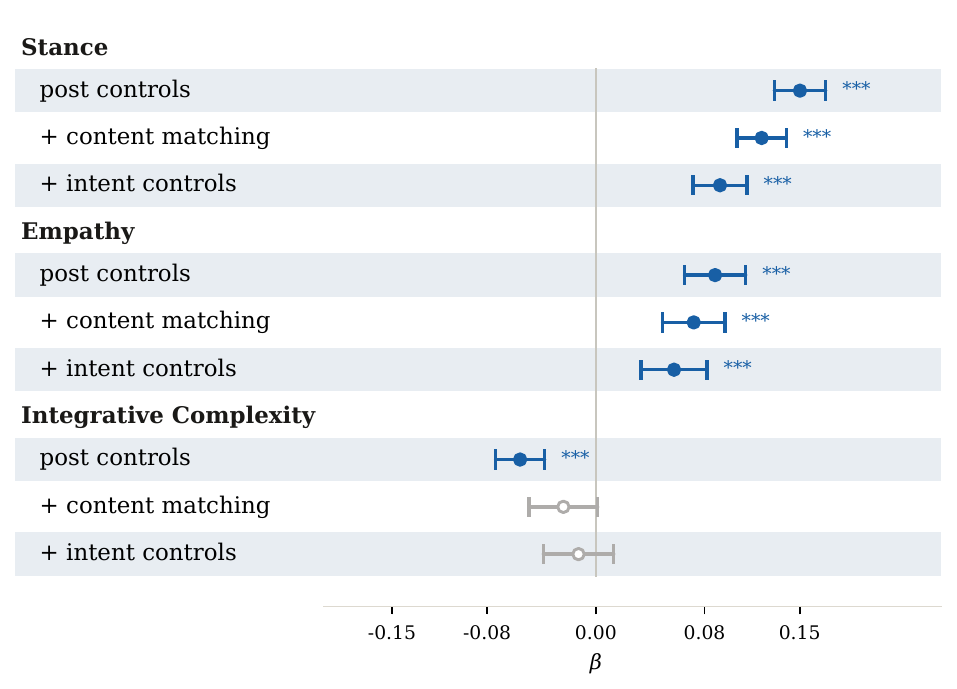}
    \caption{Associations of parent narrativity, measured via the Perspective API's ``personal story'' attribute, with mean child stance, empathy, and integrative complexity, under varying levels of controls for text length, content, and intent.}
    \label{fig:personalStory_main_results_grouped}
\end{figure}

\textsc{NarraBERT} is based on a two-tier taxonomy that organizes subdimensions into $3$ high-level dimensions: agency, setting, and events. The constituent subdimensions for agency and setting are scored on a 5-point Likert scale and are operationalized in the
\texttt{CLS-Lab/narrative-likert-roberta}\footnote{\url{https://huggingface.co/CLS-Lab/narrative-likert-roberta}} model, which predicts each subdimension with a separate regression head. The event subdimensions differ substantially (they are not
scored on a Likert scale), which complicates our use case: synthesizing a composite metric.

\begin{figure}[h]
    \centering
    \includegraphics[width=0.9\columnwidth]{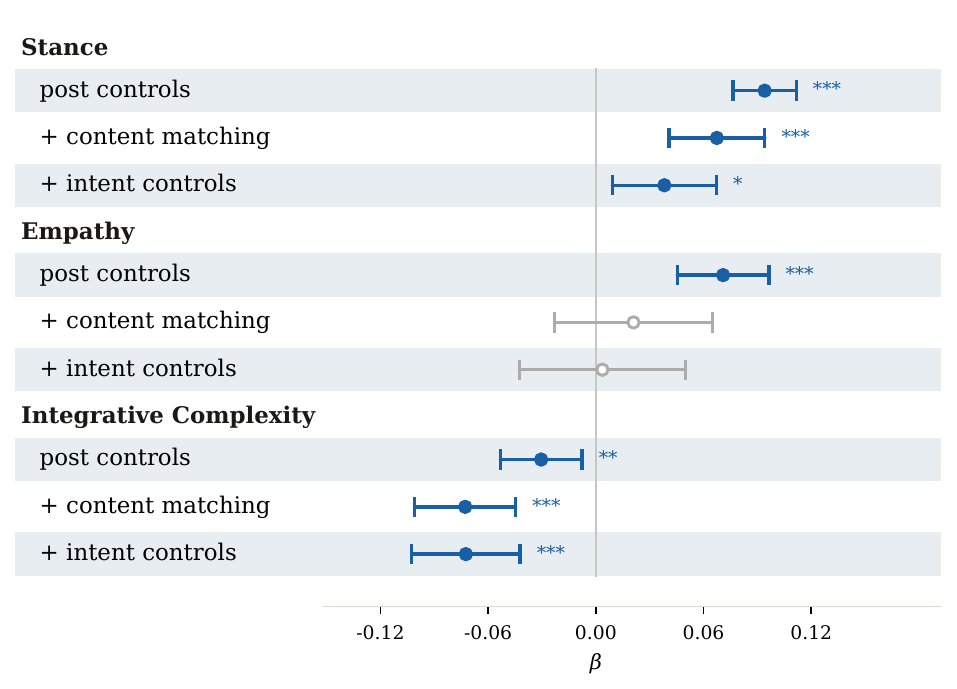}
    \caption{Associations of parent narrativity, measured via a composite measure of narrativity adapted from \textsc{NarraBERT} \cite{Johnson2026-zj}, with mean child stance, empathy, and integrative complexity, under varying levels of controls for text length, content, and intent.}
    \label{fig:narrabert_main_results_grouped}
\end{figure}

To address this, we incorporate the salient aspects of the event dimension definition into a single scaled measure that captures the degree to which an utterance is composed of a causal sequence of events. The prompt template, which defines the 5-point scale in detail, is
provided in App. \ref{app:prompt-templates-eventCentricity}. 
Two authors independently rated $N=39$ utterances using the scale, achieving substantial agreement (Cohen’s quadratic-weighted $\kappa=0.66$). Agreement between one author's annotations and \texttt{Qwen3.5-9B} was moderate ($\kappa=0.55$), supporting the adapted model-based event centricity metric for our use case.

To aggregate the individual scale predictions into a composite narrativity measure, there are two steps. Because \textsc{NarraBERT} is trained on passages of at most $200$ tokens, we first compute subdimension scores by splitting each utterance into consecutive, non-overlapping context windows, scoring each window independently, clamping its predictions to the $[1,5]$ range of the scale, and taking, for each instance and
subdimension, the max score over windows. Event centricity does not require this step due to the larger context window of \texttt{Qwen3.5-9B}. We then perform mean-aggregation at the higher-level tiers, averaging the subdimensions within agency and within setting; the sole event centricity is used as is. A final mean over the three scores produces a single composite
narrativity score, weighting the three parts of the taxonomy equally. For matching, we treat a composite score $\geq 3$ (the scale midpoint) as a story.

We report content-matched results for \textsc{ArgusStory} (Fig. \ref{fig:argus_main_results_grouped}), \textsc{PersonalStory} (Fig. \ref{fig:personalStory_main_results_grouped}), and adapted \textsc{NarraBERT} (Fig. \ref{fig:narrabert_main_results_grouped}). The trends observed with our \textsc{StorySeeker} metric largely hold for the alternative narrativity measures.

\subsection{Cosine Similarity Threshold for Matching}
\label{app:sensitivity-analysis}
Table \ref{tab:sensitivity-cosine} reports the main results under differing cosine similarity thresholds for the content-matched dataset. 

\subsection{Within-Pair Differences}
\label{app:pair-fe}
Our primary specification relies on matching, with a random intercept per pair, but its estimate is not limited to within-pair differences. As a check, we instead regress each pair's story-minus-non-story difference in the outcome on its differences in narrativity, length, and post status. Since this combines each pair into one data point, both parents must come from the same subreddit for the model to keep its subreddit random effects, so we re-match parents within subreddits (same procedure and threshold). As shown in Table~\ref{tab:robustness-pair-fe}, the results generally hold under every narrativity measure, while IC keeps its sign but attenuates (\textsc{StorySeeker}: $-0.04$ to $-0.02$) and is n.s. under \textsc{NarraBERT}.

\section{Reply Count and Length}
\label{app:participation}
Since we sample parents with at least one child, we cannot observe whether narrativity affects whether a parent receives replies or who replies. Among sampled parents, stories receive more children than their non-story counterparts ($3.5$ vs. $2.6$), but when we refit our content-matched model with the (log) number of children as the outcome, narrativity is not associated with it ($p=.52$). Moreover, the number of children is only weakly correlated with our outcome variables ($|r| \leq 0.07$). With mean (log) child length as the outcome, however, narrativity predicts slightly shorter child comments ($\beta=-0.04$), and child length is strongly correlated with IC ($r=0.56$). Since reply length follows the parent, we do not control for it, and more work is needed to disentangle reply length from IC.

\section{Preliminary Qualitative Analysis: Narrative Patterns That Lead to High Integrative Complexity}
\label{app:qual-ic}
Manually inspecting $\sim100$ highly narrative parents associated with high and low integrative complexity (IC), respectively, a few patterns emerge. IC-producing parents tend to present situations or opinions without a clear resolution, often through epistemic humility, conditionals, counterfactuals, and curiosity about alternative perspectives. In contrast, parents associated with low IC more often convey certainty and seem less interested in differing interpretations. That said, the pattern is noisy, and similar messages can lead to highly variable IC, highlighting the context-sensitivity of narrative effects on downstream conversation.

\section{Compute Requirements}
\label{sec:compute-requirements}
Approximately $100$ NVIDIA RTX $A6000$ GPU hours are required to replicate our results.

\section{Code and Data Release}
\label{app:release}
We publicly release our code and our curated dataset of the sampled Reddit post and comment IDs with their model scores at \url{https://github.com/joel-mire/narrative-conversational-influence}. The code is licensed under MIT, and the data under CC BY-NC 4.0.

\end{document}